%% file: main.tex
\documentclass[11pt]{article}

\usepackage{geometry}
\usepackage[english]{babel}
\usepackage[utf8]{inputenc}
\usepackage[T1]{fontenc}

\usepackage[dvipsnames]{xcolor}   
\usepackage{tcolorbox}

\usepackage{graphicx}
\usepackage{subcaption}
\usepackage{float}
\usepackage{booktabs}
\usepackage{multirow}
\usepackage{makecell}
\usepackage{array}
\usepackage{longtable}
\usepackage{tabulary}
\usepackage{wrapfig}
\usepackage{rotating}
\usepackage{enumitem}
\usepackage{tikz}
\usepackage{pgf}
\usepackage{listings}

\usepackage{amsmath,amsfonts,amsthm,bbm,amssymb}
\usepackage{mathtools}
\mathtoolsset{showonlyrefs}
\usepackage{mathrsfs}
\usepackage{dsfont}
\usepackage{scalerel}

\usepackage{natbib}
\usepackage{xr-hyper}
\usepackage[
  colorlinks,
  citecolor=blue,
  linkcolor=red,
  anchorcolor=red,
  urlcolor=blue
]{hyperref}

\usepackage{authblk}
\usepackage{todonotes}

\definecolor{yg}{RGB}{245, 75, 66}

\input{macro}

\title{Doubly robust mediation analysis of recurrent events with time-varying mediators and a terminal event}
\date{\today}
\author{%
  Yu Gui\textsuperscript{1},~
  Zhimei Ren\textsuperscript{1},~
  Dylan Small\textsuperscript{1},~
  Ashkan Ertefaie\textsuperscript{2}\thanks{Corresponding author: \texttt{ashkan.ertefaie@pennmedicine.upenn.edu}}\\
  \small\textsuperscript{1}Department of Statistics and Data Science, The Wharton School, University of Pennsylvania\\
  \small\textsuperscript{2}Department of Biostatistics, Epidemiology \& Informatics, University of Pennsylvania
}

\begin{document}

\maketitle

\begin{abstract}
In many studies, time-varying mediators and confounders are measured at scheduled visits, while recurrent events and death are observed in continuous time.
We focus on mediation analysis in this scenario, and our framework allows earlier events to influence later mediators, confounders, and event rates.
Using stochastic mediator interventions at each visit, we define direct and indirect effects on the mean cumulative event count before death or the end of follow-up.
We establish identification through recursive outcome regression and inverse probability weighting.
Since estimators based on either approach alone are sensitive to model misspecification, we obtain a doubly robust estimator by explicitly deriving the efficient influence function and using it to construct a cross-fitted one-step estimator.
An exact bias decomposition establishes double robustness when either the weights or a coherent set of outcome regressions and event-rate models is estimated consistently.
The effectiveness of our approach has been demonstrated through numerical simulations, where, with recurrent-event feedback and shared frailty, it exhibits low bias when either the outcome models or the transport weights are misspecified.
\end{abstract}

\addtocontents{toc}{\protect\setcounter{tocdepth}{0}}

\input{paper}

\input{simu}

\bibliographystyle{apalike}
\bibliography{refs}

\addtocontents{toc}{\protect\setcounter{tocdepth}{3}}
\tableofcontents

\appendix
\input{append}

\end{document}

%% file: macro.tex
\usepackage{mdframed}
\usepackage{kantlipsum}

\mdfdefinestyle{myenvs}{%
  hidealllines=true,%
  nobreak=true, 
  leftmargin=0pt,
  rightmargin=0pt,
  innerleftmargin=0pt,
  innerrightmargin=0pt,
}

\theoremstyle{plain}
\newmdtheoremenv[style=myenvs]{theorem}{Theorem}
\newmdtheoremenv[style=myenvs]{proposition}[theorem]{Proposition}
\newmdtheoremenv[style=myenvs]{lemma}[theorem]{Lemma}
\newmdtheoremenv[style=myenvs]{example}[theorem]{Example}
\newmdtheoremenv[style=myenvs]{corollary}[theorem]{Corollary}
\theoremstyle{definition}
\newmdtheoremenv[style=myenvs]{definition}[theorem]{Definition}
\newtheorem{condition}[theorem]{Condition}
\theoremstyle{remark}

\newtheorem{assumption}{Assumption}

\newcommand{\dd}{\mathsf{d}}              
\newcommand{\Pn}{\mathbb{P}_n}             

\newcommand{\var}{\mathrm{Var}}
\newcommand{\indep}{\rotatebox[origin=c]{90}{$\models$}}

\usepackage{xspace}

\def\##1\#{\begin{align}#1\end{align}}
\def\$#1\${\begin{align*}#1\end{align*}}

\definecolor{myblue}{rgb}{.8, .8, 1}
\definecolor{mathblue}{rgb}{0.2472, 0.24, 0.6} 
\definecolor{mathred}{rgb}{0.6, 0.24, 0.442893}
\definecolor{mathyellow}{rgb}{0.6, 0.547014, 0.24}
\definecolor{revorange}{rgb}{0.85, 0.45, 0.0}  
\definecolor{revlightblue}{rgb}{0.0, 0.45, 0.75}  
\definecolor{revgreen}{rgb}{0.0, 0.5, 0.0}  
\definecolor{revblue}{rgb}{0.0, 0.3, 0.7}  

\newcommand{\calA}{{\mathcal{A}}}

\newcommand{\calF}{{\mathcal{F}}}
\newcommand{\calG}{{\mathcal{G}}}
\newcommand{\calH}{{\mathcal{H}}}

\newcommand{\calJ}{{\mathcal{J}}}

\newcommand{\calL}{{\mathcal{L}}}

\newcommand{\calT}{{\mathcal{T}}}

\newcommand{\calV}{{\mathcal{V}}}

\newcommand{\barL}{{\bar{L}}}
\newcommand{\barM}{{\bar{M}}}
\newcommand{\barN}{{\bar{N}}}

\newcommand{\barR}{{\bar{R}}}

  \def\EE{\mathbb{E}}

  \def\PP{\mathbb{P}}
  
  \def\RR{\mathbb{R}}

\def\hat{\widehat}
\def\tilde{\widetilde}

\def\Nobs{N}
\def\Nstar{N_*}

\newcommand{\notY}{\texttt{{\rm post}}}

\DeclareTextFontCommand{\texttt}{\ttfamily\upshape}

%% file: paper.tex
\section{Introduction}\label{sec:intro}

Mediation analysis seeks to characterize the mechanisms through which a treatment affects an outcome by decomposing its total effect into direct and indirect components. Natural direct and indirect effects generally require strong causal assumptions, including cross-world independence and the absence of exposure-induced mediator–outcome confounding \citep{robins1992identifiability,pearl2022direct,vanderweele2015explanation}. Randomized interventional effects instead replace the individual’s natural mediator value with a draw from a treatment-specific mediator distribution \citep{robins2003semantics,geneletti2007identifying,didelez2012direct,vanderweele2014effect}. These effects can accommodate exposure-induced mediator–outcome confounding without requiring cross-world independence and have motivated a substantial literature on interventional mediation analysis \citep{lin2017interventional,vansteelandt2017interventional,diaz2021nonparametric}.

Longitudinal studies introduce additional challenges because mediators and mediator–outcome confounders may vary over time, depend on prior history, and be affected by treatment. In such settings, the canonical natural direct and indirect effects are generally not identifiable \citep{avin2005identifiability}. Building on interventional effects, \cite{zheng2017longitudinal} formulated longitudinal mediation through sequential conditional mediator distributions and developed efficient, multiply robust estimators, while \cite{diaz2023efficient} provided general identification results and nonparametrically efficient, doubly robust estimators. These interventional direct and indirect effects are population-level contrasts between stochastic mediator interventions. They need not represent individual-level mechanistic mediation \citep{miles2023causal}.

In many clinical settings, the outcome of interest is a recurrent-event process, such as repeated hospitalizations, infections, or disease exacerbations, rather than a single endpoint. The cumulative number of events over time can provide a clinically meaningful measure of disease burden because an analysis restricted to the first event discards subsequent morbidity. Recurrent events, however, are often accompanied by a terminal event such as death. Death is not merely a censoring event: it terminates the accumulation of recurrent events and truncates all subsequent mediator and covariate measurements. Accordingly, the expected cumulative count before death depends jointly on the recurrent-event and survival processes. Consequently, an effect on the expected cumulative count before death may arise through changes in the recurrent-event rate among those alive, changes in survival, or both. Mediation analysis for this outcome must therefore preserve the joint evolution of the recurrent-event and terminal-event processes.
This problem is further complicated by longitudinal feedback. Mediators and mediator–outcome confounders are repeatedly measured, depend on previous measurements, and may themselves be affected by treatment. In addition, prior recurrent events may affect subsequent mediators, confounders, visit processes, and the future rates of recurrence and death. Thus, the recurrent-event history is simultaneously part of the outcome process and part of the evolving history that determines later mediator and outcome processes. This dependence distinguishes the setting from standard longitudinal mediation with a point outcome or a single discrete-time event.

Existing longitudinal mediation methods generally target an outcome measured at the end of follow-up or a single-event survival endpoint. A complementary literature considers mediation with a longitudinal mediator and a time-to-event outcome \citep{vansteelandt2019mediation,didelez2019defining}, but does not provide semiparametrically efficient, doubly robust estimation for recurrent-event burden. Separately, a substantial literature has developed nonparametric and semiparametric methods for recurrent events in the presence of a terminal event \citep{cook1997marginal,ghosh2000nonparametric,ghosh2002marginal,schaubel2010estimating}, with more recent work considering causal effects and mediation for recurrent outcomes \citep{su2020doubly,chen2024robust}. However, the closest existing recurrent-event mediation method assumes a time-fixed mediator. Existing methods therefore do not address a death-stopped recurrent-event count with longitudinal mediators and confounders, in which prior recurrent events feed back into subsequent mediator, recurrence, and death processes.

Our contributions are as follows. First, we formulate interventional mediation analysis for a hybrid longitudinal setting in which mediators and confounders are measured at scheduled visits, recurrent events and death evolve continuously, and prior recurrent events may affect subsequent mediator, confounder, recurrence, and death processes. We target direct and indirect effects on the regime-specific mean cumulative recurrent-event count before death, treating death as part of the outcome process rather than as censoring. Second, under consistency, baseline and sequential exchangeability, positivity, and independent censoring conditional on treatment and baseline covariates, we establish identification through both a backward \(Q\)-recursion and an inverse-probability-weighted transport representation. Third, we derive the efficient influence function in the corresponding observed-data model, including its recurrent-event and death-martingale components, and construct a cross-fitted one-step estimator. Fourth, we obtain an exact bias decomposition and establish double robustness of point estimation when either the transport-weight system or the coherent outcome-dynamics system is consistently estimated. Fifth, we show that the mediator density ratios and history-transport weights admit Riesz-representer characterizations, allowing direct estimation without modeling high-dimensional conditional densities. We evaluate the finite-sample performance and robustness of the proposed estimators in simulation studies.


\section{Data structure, intervention, and causal estimand}
\subsection{Notation and Data structure}
\label{sec:setup}

We formalize a hybrid longitudinal process: mediators and confounders are recorded at scheduled visits, whereas recurrent events, death, and censoring evolve in continuous time.
Separating these two time scales is essential because an event between visits may change the next visit's history, and death determines whether that visit is reached.
We use $L_0$ to denote baseline covariates. 
Throughout this paper, $A\in\{0,1\}$ is a static binary treatment, and
$R_s\in\RR^{d_r}$, $M_s\in\RR^{d_m}$, and $L_s\in\RR^{d_l}$ are, respectively, the pre-mediator confounders, the mediator of interest, and the post-mediator confounders at visit~$s \in [K]=\{1,2,\cdots,K\}$.
Let $\tilde T = D\wedge C$, where $D$ is the terminal event (death) time, and $C$ is the right-censoring time. 
We use $\Delta = I(D\leq C)$ to indicate that the terminal event is observed before censoring.
For the recurrent event, we use $\Nstar(t)$ to denote the uncensored continuous-time counting process on $[0,\tau]$. 

To avoid ambiguity between discrete visits and continuous time, we unify them on the continuous-time scale: for each visit $s \in [K]$, we use $t_s \in [0,\tau]$ to denote the corresponding time of this visit, i.e., visits occur at time $0 = t_0 < t_1 < \cdots < t_K < t_{K+1} = \tau$.
The landmark visit for a continuous time $t$ is denoted by $[t] = \max\{s\in\{1,\ldots,K\}:t_s\leq t\}$, with the convention $[t] = 0$ on $[0, t_1)$.

\paragraph{Within-visit causal ordering.}
The visit-level triple $(R_s,M_s,L_s)$ is recorded if and only if the subject is alive and uncensored at visit~$s$, i.e.\ on $\{\tilde T\geq t_s\}$.
At each visit $s$, the observed triple obeys
\[
R_s \;\longrightarrow\; M_s \;\longrightarrow\; L_s,
\]
and a subject reaches visit~$s{+}1$ (and therefore produces $R_{s+1}$) if and only if $I(\tilde T \geq t_{s + 1}) = 1$.

\paragraph{Stopped processes and survival indicator.}
With the underlying recurrent-event counting process $\Nstar(t)$, and the death and censoring events, the interrupted counting processes are defined by
\begin{align*}
\Nobs(t) &= \Nstar(t\wedge\tilde T) &&\text{(recurrent events, frozen at }\tilde T\text{)}, \\
\Nobs_D(t) &= I(\tilde T\leq t,\,\Delta = 1) &&\text{(death indicator process)}, \\
\Nobs_C(t) &= I(\tilde T\leq t,\,\Delta = 0) &&\text{(censoring indicator process)}.
\end{align*}
Here, $\Nobs(t)$ is the observed stopped recurrent-event counting process on $[0,\tau]$, while the latent uncensored process $\Nstar(t)$ is not always observable.
We also define three at-risk indicators
\begin{equation}\label{eq:at-risk}
Y_D(t)=I(D\geq t),\quad Y_C(t)=I(C\geq t),\quad Y(t)=Y_D(t)Y_C(t)=I(\tilde T\geq t).
\end{equation}

\paragraph{Histories at each visit.}
Write $\barL_s = (L_1,\ldots,L_s)$, $\barR_s = (R_1,\ldots,R_s)$, $\barM_s = (M_1,\ldots,M_s)$, and $\barN_{s-} = \Nobs(\cdot)|_{[0,t_s)}$ for the observed recurrent-event path before time~$t_s$.
This path is observed whenever visit $s$ is reached, and conditioning on the event that visit $s$ is reached, one also has $\barN_{s-} = \Nstar(\cdot)|_{[0,t_s)}$.
The recurrent-event path may affect later-visit variables and alter the predictability of event and death intensities between visits.
We define three within-visit histories at visit~$s$ as follows
\begin{align}\label{eq:histories}
& H^R_s = (L_0,\, \barL_{s-1},\, \barR_{s-1},\, \barM_{s-1},\, \barN_{s-},\,\Nobs_D(t_s-),\,\Nobs_C(t_s-)), \\
& H^M_s = (H^R_s, R_s), \quad H^L_s = (H^M_s,M_s), \quad H^{\notY}_s = (H^L_s,L_s).
\end{align}
Intuitively, $H^R_s$ is the ``just-before-$R$'' history, $H^M_s$ adds $R_s$ (the just-before-$M$ history), and $H^L_s$ further adds $M_s$ (the just-before-$L$ history).
The event path $\barN_{s-}$ runs through $t_s-$ because events on $(t_{s-1},t_s)$ may affect $R_s$ under feedback.
We abbreviate $H_s = H^M_s$ for the pre-mediator history used in the assumptions and estimand below.
Where useful, observed visit histories including $A$ are denoted $\calG^X_s=\sigma(H^X_s, A)$ for $X \in \{R,M,L\}$.

\paragraph{Observations.}
With the notations above, we first define $(R_s^{\mathrm{full}}, M_s^{\mathrm{full}}, L_s^{\mathrm{full}})$ to denote the visit-$s$ variables under the individual's actual treatment and natural mediator history, in the absence of censoring.
They equal the recorded values when $D\wedge C\ge t_s$ and are set to zero after death, i.e., $(R_s,M_s,L_s)=I(D\wedge C\ge t_s)(R_s^{\mathrm{full}},M_s^{\mathrm{full}},L_s^{\mathrm{full}})$. 
Accordingly, we define $\calF_t^{\mathrm{full}}$, the uncensored full-data filtration generated by the variables observed up to $t$ in the absence of censoring:
\[
\calF_t^{\mathrm{full}} = \sigma\bigl(L_0,\, A,\, \{(R^{\mathrm{full}}_s,M^{\mathrm{full}}_s,L^{\mathrm{full}}_s):s\leq[t]\},\, \{\Nstar(u \wedge D),\,I(D \leq u):u\leq t\}\bigr).
\]
Throughout the paper, we omit the superscript $\mathrm{full}$ from visit variables and their histories when referring to the uncensored full-data process.
With the presence of censoring, we can observe $n$ i.i.d.\ copies of
\begin{equation}\label{eq:data}
O = \bigl(L_0,\; A,\; (R_s, M_s, L_s)_{s=1}^{K},\; \Nobs(\cdot),\; \tilde{T},\; \Delta\bigr).
\end{equation}
In the full-data formulation, the visit variables are defined through death and are set to zero after death only as a bookkeeping convention.
In \eqref{eq:data}, the same symbols denote their recorded values on $\{\tilde T \geq t_s\}$ and zero otherwise. Hence, $\tilde T$  determines which visits were actually reached and observed.
Accordingly, the observed-data filtration collects observations by time~$t$
\[
\calF_t = \sigma\bigl(L_0,\, A,\, \{(R_s,M_s,L_s):s\leq[t]\},\, \{\Nobs(u),\,\Nobs_D(u),\,\Nobs_C(u):u\leq t\}\bigr),
\]
which is right-continuous and complete. 
The left-continuous companion can be defined by $\calF_{t-} = \sigma(\bigcup_{u < t} \calF_u)$, which is the ``just-before-$t$'' history and excludes any jump at time $t$.
On $\{C\geq t\}$, the observed-data filtration $\calF_t$ and $\calF_t^{\mathrm{full}}$ agree up to the censoring indicator $\Nobs_C(\cdot)|_{[0,t]}$ (which is identically zero on this event).

\subsection{Joint density factorization}
\label{sec:density}

The observed-data likelihood factors according to a shared longitudinal history between multiple visits and continuous-time processes, in which the within-visit causal ordering takes the form $R_s \to M_s \to L_s$.
We define the following fully nonparametric conditional laws, death hazard, and recurrent-event intensity.

\smallskip\noindent\textbf{Block A: baseline and treatment.}
\begin{enumerate}[label=(\roman*),nosep]
\item $f(L_0)$: baseline covariate density.
\item $\pi_a(L_0) = \PP(A=a \mid L_0)$: treatment propensity.
\end{enumerate}

\smallskip\noindent\textbf{Block B: visit-level conditionals.} With histories $H^R_s, H^M_s, H^L_s$ as defined in~\eqref{eq:histories}, for $s=1,\ldots,K$:
\begin{enumerate}[label=(\roman*),nosep,resume]
\item $p_R^{s,a}(r_s\mid H^R_s)$: pre-mediator confounder density.
\item $g_s^a(m_s\mid H^M_s)$: mediator density.
\item $p_L^{s,a}(l_s\mid H^L_s)$: post-mediator confounder density.
\end{enumerate}

\smallskip\noindent\textbf{Block C: continuous-time counting-process likelihoods.}
The observed-data death hazard and recurrent-event intensity are denoted by $\alpha = \alpha^A, \lambda = \lambda^A$, respectively, where $\alpha^a,\lambda^a$ denote the same hazards evaluated at the intervention $A=a$.
\begin{enumerate}[label=(\roman*),nosep,resume]
\item $\alpha^a(t)\,\dd t = \PP(D\in\dd t\mid D\geq t,\,\calF^{\mathrm{full}}_{t-},\,A=a)$: death hazard, $\calF_{t-}^{\mathrm{full}}$-predictable.
The within-visit survival function is $S^a_s(u) = \exp\bigl(-\int_{t_s}^{u}\alpha^a(v)\,\dd v\bigr)$ for $u\in[t_s,t_{s{+}1}]$.
\item $\lambda^a(t)\,\dd t = \EE[\dd \Nstar(t \wedge D)\mid D\geq t,\,\calF^{\mathrm{full}}_{t-},\,A=a]$: recurrent-event rate, $\calF^{\mathrm{full}}_{t-}$-predictable.
\item $G^C(t\mid A,L_0) = \PP(C\geq t\mid A,L_0)$: censoring survival (baseline-conditional under Assumption~\ref{a:cens}). Here, we assume the censoring distribution is absolutely continuous so we can define the density in a natural way.
\end{enumerate}

\paragraph{Full likelihood.}
With notations above, the joint density of the observed data can be written as
\begin{align}\label{eq:likelihood}
p(O) ={}& \underbrace{f(L_0)\,\pi_A(L_0)}_{\text{Block A}}\cdot\underbrace{\calL_D(O)\,\calL_N(O)\,\calL_C(O)}_{\text{Block C}} \notag\\
&\cdot\underbrace{\prod_{s=1}^{K}\bigl[p_R^{s,A}(R_s\mid H^R_s)\,g_s^A(M_s\mid H^M_s)\,p_L^{s,A}(L_s\mid H^L_s)\bigr]^{Y(t_s-)}}_{\text{Block B}},
\end{align}
where the continuous-time components are the standard counting-process likelihoods defined as follows
\begin{align}
\calL_D(O) &= \prod_{u\leq\tilde T}\alpha^A(u)^{\dd \Nobs_D(u)}\,\exp\Bigl(-\int_0^{\tilde T}Y(u-)\alpha^A(u)\,\dd u\Bigr), \label{eq:LD}\\[2pt]
\calL_N(O) &= \prod_{u\leq\tilde T}\lambda^A(u)^{\dd \Nobs(u)}\,\exp\Bigl(-\int_0^{\tilde T}Y(u-)\lambda^A(u)\,\dd u\Bigr), \label{eq:LN}\\[2pt]
\calL_C(O) &= g^C(\tilde T\mid A,L_0)^{1-\Delta}\,G^C(\tilde T\mid A,L_0)^{\Delta},\qquad g^C(\cdot\mid A,L_0)=-\dd G^C(\cdot\mid A,L_0)/\dd t.
\label{eq:LC}
\end{align}

\subsection{Counterfactuals and stochastic mediator intervention}
Before stating the estimand and the assumptions for identification, we introduce the following interventional setting. For a treatment $a$ and a given (deterministic) mediation path $\bar m = (m_1,\cdots, m_K)$, we write $X^{a,\bar m}$ for the value that a random variable $X$ would take if the treatment had been set to $a$ and the mediators had been fixed to the path $\bar m$. With this convention, $R^{a,\bar m_{s-1}}_s$, $L^{a, \bar m_s}_s, \Nstar^{a, \bar m}(\cdot)$ and $D^{a,\bar m}$ denote the pre-/post-mediator confounders, the recurrent event process and the death time under such a fixed-path intervention.
We use \(\bar M=(M_1,\ldots,M_K)\) to denote the naturally observed random mediator trajectory, and \(X^{a,\bar M}\) to denote the counterfactual \(X^{a,\bar m}\) evaluated at \(\bar m=\bar M\).

The identification of natural mediation effects generally requires cross-world assumptions \citep{avin2005identifiability,miles2023causal}. This motivates us to consider a randomized intervention \citep{diaz2023efficient,zheng2017longitudinal}.
At visit $s$, recall that $g_s^b(\cdot\mid h)$ denotes the conditional density of $M_s$ given $(H_s^M=h,A=b,Y(t_s-)=1)$.
Replacing the deterministic path $\bar m$ by a draw from the alternative-treatment mediator distribution $g^{a^*}_s$ yields the randomized intervention counterfactuals indexed by the pair $(a,a^*)$, in which, treatment acts as $a$ on every component except the mediator whose conditional distribution is instead borrowed from $a^*$.
Accordingly, we write $X^{a,a^*}$ for the corresponding variables, which gives us $R_s^{a,a^*}$, $M_s^{a,a^*}$, $L_s^{a,a^*}$, $\Nstar^{a,a^*}(\cdot)$, $D^{a,a^*}$, with histories $H^{M,a,a^*}_s$.
Equivalently, the randomized-intervention counterfactuals under regime $(a,a^*)$ are defined recursively by drawing $M_s^{a,a^*}\sim g_s^{a^*}(\cdot\mid H^{M,a,a^*}_s)$ and propagating $R_s^{a,a^*}=R_s^{a,\barM_{s-1}^{a,a^*}}$, $L_s^{a,a^*}=L_s^{a,\barM_s^{a,a^*}}$, $\Nstar^{a,a^*}=\Nstar^{a,\barM^{a,a^*}}$, $D^{a,a^*}=D^{a,\barM^{a,a^*}}$.  
Accordingly, let $\calF^{a,a^*}_u$ denote the completed right-continuous filtration generated by $L_0$ and the history from the $(a,a^*)$-regime through $u$.
We denote the associated law and expectation under this cross-world regime by $P^{a,a^*}$ and $\EE^{a,a^*}$.
For later use, we also denote $N^a(t) = \Nstar^a(t \wedge D^a)$ for the count under treatment $a$ alone, with the mediator evolving naturally.

\subsection{Estimand: marginal mean of cumulative recurrent events}
For a recurrent outcome, a clinically interpretable target is the expected number of events accumulated by time $t$, counting events only while the subject is alive.  This marginal mean function is a standard summary of recurrent-event burden in the presence of a terminal event \citep{cook1997marginal,ghosh2000nonparametric,schaubel2010estimating}.  More concretely, in the cross-world regime with the pair $(a,a^*)$, we consider the marginal mean of cumulative recurrent events (MMCURE):
\begin{equation}\label{eq:mmcure}
F_{a,a^*}(t) = \EE^{a,a^*}\bigl[\Nstar^{a,a^*}(t\wedge D^{a,a^*})\bigr] = \int_0^t \psi_{a,a^*}^{N}(u)\,\dd u.
\end{equation}
where $\EE^{a,a^*}$ is the expectation taken over the interventional regime and
\begin{equation}\label{eq:marginal-rate}
\psi_{a,a^*}^{N}(u)
=\EE^{a,a^*}\left[I\{D^{a,a^*}\ge u\}
\lambda^a\left(u\mid\calF_{u-}^{a,a^*}\right)\right]
\end{equation}
is the marginal recurrent-event rate under that same regime.  
The symbol $\lambda^a(u\mid\calF_{u-}^{a,a^*})$ should be read as the structural intensity function $\lambda^a(u \mid\cdot)$ evaluated at the cross-world intervention history $\calF_{u-}^{a,a^*}$.
For a binary treatment, the total contrast admits the following decomposition
\begin{equation}\label{eq:decomp}
\underbrace{F_{1,1}(t)-F_{0,0}(t)}_{\text{total effect}}
=\underbrace{F_{1,1}(t)-F_{1,0}(t)}_{\text{interventional indirect effect}}
+\underbrace{F_{1,0}(t)-F_{0,0}(t)}_{\text{interventional direct effect}}.
\end{equation}
We refer to the three contrasts in~\eqref{eq:decomp} as the total effect (TE), interventional indirect effect (IIE), and interventional direct effect (IDE), respectively.
The indirect contrast changes the mediator distribution from that under control to that under treatment while holding all other mechanisms fixed at their treatment levels.
The direct contrast changes those remaining mechanisms while holding the mediator distribution at control.  
When $a^*=a$, the mediator is redrawn from the same conditional law that operates under treatment $a$, so
$F_{a,a}(t)$ reduces to the usual treatment-$a$ counterfactual marginal mean.

\input{assumptions}

\section{Identification}
\label{sec:id}
The assumptions presented in Section~\ref{sec:assump} identify a post-intervention law obtained by retaining the treatment-$a$ mechanisms for confounders and events while replacing each mediator density by its treatment-$a^*$ counterpart.  
In this section, we express the resulting MMCURE in two complementary ways.  
The backward recursion in Section~\ref{sec:recursion} motivates outcome-regression estimators, whereas the weighting formula in Section~\ref{sec:F-ipw} motivates the inverse-probability-weighted estimator.  
As each of the outcome-regression and the inverse-probability-weighted estimators is sensitive to the misspecification in either regression or weight models, their combination underlies the efficient and doubly robust procedures developed in Sections~\ref{sec:eif-F} and~\ref{sec:dr}.

\subsection{Identification via backward \texorpdfstring{$Q$}{Q}-recursion}
\label{sec:recursion}
We target $F_{a,a^*}(t)$ directly via a backward recursion of cumulative regression-functions.
The $g$-formula for this problem must alternate between discrete visit-level integration and continuous-time evolution.  
For each time $u$, the recursion below starts from the survivor-weighted recurrent-event rate at $u$, integrates the most recent visit variables in reverse causal order, and then propagates through the preceding recurrent-event/death interval.  
Integrating the resulting rate regression over $u\le t$ gives the cumulative target.

Every expectation under $\EE^{a,a^*}$ below is evaluated chronologically through the identified kernels $p_R^{s,a}$, $g_s^{a^*}$, $p_L^{s,a}$, $\alpha^a$, and $\lambda^a$, at the evolving intervention history.
Fix $u\in[0,t]$, put $j=[u]$, and set
\[
Z_u=I(D\ge u)\,\lambda^a(u\mid\calF_{u-}^{a,a^*}).
\]
If $j\ge1$, initialize just after the last visit before $u$ by
\begin{equation}\label{eq:Q-init-only}
\bar Q_{\notY}^{j}(u)=\EE^{a,a^*}\bigl[Z_u\bigm| H_{j}^{\notY},\,D\ge t_{j}\bigr].
\end{equation}
For $r=j,j-1,\ldots,1$, integrate the visit-$r$ variables backward,
\begin{align}
\bar Q_L^{r}(u)&=\int \bar Q_{\notY}^{r}(u;H_r^L,l_r)\,p_L^{r,a}(l_r\mid H_r^L)\,\dd l_r, \label{eq:QL}\\
\bar Q_M^{r}(u)&=\int \bar Q_L^{r}(u;H_r^M,m_r)\,g_r^{a^*}(m_r\mid H_r^M)\,\dd m_r, \label{eq:QM}\\
\bar Q_R^{r}(u)&=\int \bar Q_M^{r}(u;H_r^R,r_r)\,p_R^{r,a}(r_r\mid H_r^R)\,\dd r_r, \label{eq:QR}
\end{align}
and, when $r\ge2$, pass across the preceding continuous-time interval by the joint recurrent-event/death transition
\begin{equation}\label{eq:QY}
\bar Q_{\notY}^{r-1}(u)=\EE^{a,a^*}\bigl[I(D\ge t_r)\,\bar Q_R^{r}(u)\bigm| H_{r-1}^{\notY},\,D\ge t_{r-1}\bigr].
\end{equation}
Finally, with the backward recursive regression models above, define the baseline transition
\begin{equation}\label{eq:Q0}
\bar Q_0(u;L_0)=\begin{cases}
\EE^{a,a^*}\bigl[Z_u\mid L_0\bigr],& j = [u] =0,\\[2pt]
\EE^{a,a^*}\bigl[I(D\ge t_1)\,\bar Q_R^{1}(u)\mid L_0\bigr],& j = [u] \ge1.
\end{cases}
\end{equation}
The cumulative $Q$-functions used below are
\begin{equation}\label{eq:Q-tilde-def}
\tilde Q_\ell^{s}(t) = \int_0^t \bar Q_\ell^{s}(u)\,\dd u, \qquad \ell\in\{R,M,L,\notY\}, \qquad  \tilde Q_0(t)=\int_0^t\bar Q_0(u)\,\dd u,
\end{equation}
where, by the convention $\bar Q_\ell^{s}(u)=0$ for $s>[u]$, only $u\geq t_{s}$ contribute to $\tilde Q_\ell^{s}(t)$.
Below, we suppress the argument $L_0$ and write $\tilde Q_0(t)$ when the baseline dependence is clear. 
Then, we have the following identification result.

\begin{proposition}\label{thm:F-id}
Under Assumptions~\ref{a:consist}-\ref{a:process}, 
$F_{a,a^*}(t) \;=\; \EE_{L_0}\bigl[\tilde Q_0(t;\,L_0)\bigr].$
\end{proposition}
We note that the identification in Proposition~\ref{thm:F-id} depends on $f(L_0)$, $\{p_R^{s,a},g_s^{a^*},p_L^{s,a}\}$, $\alpha^a$, and $\lambda^a$, and does not depend on $\pi_a$ or $G^C$. Section~\ref{sec:eif-F} verifies the corresponding treatment- and censoring-score orthogonality.

\subsection{IPW representation}
\label{sec:F-ipw}
The same intervention law can be recovered by reweighting observed subjects in arm $a$.  At each reached visit, the density ratio below replaces the observed mediator law $g_s^a$ by the reference law $g_s^{a^*}$.
Multiplying these ratios sequentially transports the mediator history.

Concretely, define the density ratio at visit-$s$ by
\begin{align}
\rho_s(M_s \mid H_s) = 
\begin{cases}
\frac{g_s^{a^*}(M_s\mid H_s)}{g_s^a(M_s\mid H_s)}, & \tilde T \geq t_s,\\
1, &\text{otherwise}.
\end{cases}
\end{align}
Accordingly, define the cumulative mediator density ratio,
\begin{equation}\label{eq:dens-ratio}
\Pi_{s} = \prod_{r=1}^{s}\rho_r(M_r \mid H_r),\qquad \Pi_0=1,
\end{equation}
and its predictable continuous-time version $\Pi(u-)=\prod_{s:t_s<u}\rho_s(M_s \mid H_s)$. 
The visit-level continuous-time weight is defined by
\begin{equation}\label{eq:W}
V^{s} = \frac{I(A{=}a)}{\pi_a(L_0)}\cdot\frac{Y(t_{s}-)}{G^C(t_{s}\mid A,L_0)},\qquad
W(t) = \frac{I(A{=}a)}{\pi_a(L_0)}\cdot\frac{Y(t-)}{G^C(t\mid A,L_0)}\cdot\Pi(t-).
\end{equation}
The treatment and censoring factors recover the arm-$a$ uncensored risk set, and $\Pi(u-)$ transports all mediators observed strictly before
$u$.  This gives the following IPW representation.

\begin{proposition}\label{prop:ipw-F}
Under Assumptions~\ref{a:consist}-\ref{a:process},
\[
F_{a,a^*}(t) \;=\; \EE\left[\int_0^t W(u)\,\dd \Nobs(u)\right], \qquad \dd \Nobs(u)=I(\tilde T\geq u)\,\dd \Nstar(u).
\]
\end{proposition}

Proposition~\ref{thm:F-id} and Proposition~\ref{prop:ipw-F} have provided two complementary ways to identify the estimand $F_{a,a^*}(t)$ from observed data.
However, we note that in practice, with plug-in estimators in each identification route, consistency relies heavily on the well-specification of the models: outcome regression models for Proposition~\ref{thm:F-id} and weight models for Proposition~\ref{prop:ipw-F}.
Hence, the lack of double robustness motivates us to derive the augmented-IPW (AIPW) estimator to bridge these two identification routes and obtain a more efficient estimator. 
The derivation of AIPW requires characterization of influence functions for nuisances in the model, which are presented in the following section.

\section{Efficient influence function for \texorpdfstring{$F_{a,a^*}(t)$}{F}}
\label{sec:eif-F}

The efficient influence function (EIF) is the canonical gradient of $F_{a,a^*}(t)$. It is the mean-zero function that describes the first-order sensitivity of $F_{a,a^*}(t)$ to perturbations of every factor in the observed-data law.
As mentioned in previous sections, to overcome the misspecification of both $Q$-recursion and IPW, EIF is a crucial building block for the doubly robust AIPW estimator.
In this section, we explicitly present the EIF in Theorem~\ref{thm:eif-F} and how it leads to a doubly robust estimator in Section~\ref{sec:dr}.

With the joint density in \eqref{eq:likelihood}, conditional centering, chronological ordering, and the absence of simultaneous jumps yield the orthogonal decomposition (see more details in Appendix~\ref{app:proof-eifF})
\begin{align}
\label{eq:tangent-sum}
\calT = \calT_{L_0}\oplus\calT_\pi\oplus\bigoplus_{s=1}^K\bigl(\calT_{p_R^s}\oplus\calT_{g_s}\oplus\calT_{p_L^s}\bigr)\oplus\calT_\alpha\oplus\calT_\lambda\oplus\calT_C.
\end{align}
The summands correspond, in order, to the baseline distribution, treatment mechanism, three nodes at each visit, death hazard, recurrent-event rate, and censoring mechanism.

\paragraph{Preliminaries and notations.}
Define the {observed-data} martingale increments using the realized treatment label $A$:
\[
\dd M_D(u) = \dd M_D^A(u)=\dd \Nobs_D(u)-Y(u-)\,\alpha^A(u)\,\dd u,\quad
\dd M_N(u) = \dd M_N^A(u)=\dd \Nobs(u)-Y(u-)\,\lambda^A(u)\,\dd u,
\]
which define martingales with respect to the filtration $\{\calF_u:u\in[0,\tau]\}$ under $P$. 
Below, $\dd M_D$ and $\dd M_N$ always denote these realized-arm increments.  Because $W(u)=0$ unless $A=a$, the corresponding EIF integrals
use the arm-$a$ residuals
\[
\dd M_D^a(u)=\dd \Nobs_D(u)-Y(u-)\,\alpha^a(u)\,\dd u,\quad
\dd M_N^a(u)=\dd \Nobs(u)-Y(u-)\,\lambda^a(u)\,\dd u.
\]

The pre- and post-mediator nodes can be represented on the arm-$a$ risk set using $V^{s}\Pi_{s-1}$ and $V^{s}\Pi_{s}$.  The mediator score itself is observed in arm $a^*$, so its canonical representation requires one additional weight that transports the distribution of the pre-mediator history.
Define
\begin{equation}\label{eq:WM-def}
V^{*s}=\frac{I(A=a^*)}{\pi_{a^*}(L_0)}\frac{Y(t_{s}-)}{G^C(t_{s}\mid A,L_0)},\qquad
\omega_{s}=\frac{\dd\nu_{s}}{\dd\nu^*_{s}},\qquad
W_M^s=V^{*s}\omega_{s}(H^M_{s}),
\end{equation}
where
\[
\nu_{s}(B)=\EE\left[V^{s}\Pi_{s-1}I\{H^M_{s}\in B\}\right],\qquad
\nu^*_{s}(B)=\EE\left[V^{*s}I\{H^M_{s}\in B\}\right].
\]
By definition, for every integrable $H^M_{s}$-measurable $h$ and $H^L_{s}$-measurable $g$,
\begin{equation}\label{eq:WM-identities}
\EE[W_M^sh]=\EE[V^{s}\Pi_{s-1}h],\qquad
\EE[W_M^sg]=\EE[V^{s}\Pi_{s}g].
\end{equation}

We can now state the canonical gradient.
\begin{theorem}\label{thm:eif-F}
Fix $(a,a^*)\in\{0,1\}^2$ and $t\in[0,\tau]$.  Under Assumptions~\ref{a:consist}-\ref{a:process} and square integrability of the displayed terms, $F_{a,a^*}(t)$ is pathwise differentiable.  Its canonical gradient in the full
nonparametric observed-data model is
\begin{align}
\varphi_F(O;t) ={}& \tilde Q_0(t)-F_{a,a^*}(t) \label{eq:eifF-1}\\
&+ \sum_{s=1}^{[t]} V^{s}\,\Pi_{s-1}\bigl[\tilde Q_M^{s}(t)-\tilde Q_R^{s}(t)\bigr] \label{eq:eifF-2}\\
&+ \sum_{s=1}^{[t]} W_M^s\bigl[\tilde Q_L^{s}(t)-\tilde Q_M^{s}(t)\bigr] \label{eq:eifF-3}\\
&+ \sum_{s=1}^{[t]} V^{s}\,\Pi_{s}\bigl[\tilde Q_{\notY}^{s}(t)-\tilde Q_L^{s}(t)\bigr] \label{eq:eifF-4}\\
&- \int_0^t W(u)\,\tilde Q_D(u;t)\,\dd M_D(u)\;+\;\int_0^t W(u)\,\tilde Q_N(u;t)\,\dd M_N(u). \label{eq:eifF-DN}
\end{align}
\end{theorem}
We write $\varphi_{L_0}=\tilde Q_0(t)-F_{a,a^*}(t)$ for the baseline term, and $\varphi_R^s$, $\varphi_M^s$ and $\varphi_L^s$ for the $s$-th summands in lines~\eqref{eq:eifF-2}, \eqref{eq:eifF-3} and~\eqref{eq:eifF-4}.
We write $\varphi_\alpha$ and $\varphi_\lambda$ for the death and recurrent-event integrals in line~\eqref{eq:eifF-DN}, with their signs, so that $\varphi_F=\varphi_{L_0}+\sum_{s=1}^{[t]}(\varphi_R^s+\varphi_M^s+\varphi_L^s)+\varphi_\alpha+\varphi_\lambda$.

The notations $\tilde Q_D(u;t)$ and $\tilde Q_N(u;t)$ are introduced as follows, which are two kernels that are predictable functions that summarize how a jump at time $u$ changes the remaining burden over the horizon $ [u, t] $.  For an uncensored intervention history $h_{u-}$ reached alive, define
\begin{equation}\label{eq:QD}
\bar Q_D(u;t';h_{u-})
=\EE^{a,a^*}\left[
 I(D\ge t')\lambda^a(t'\mid\calF_{t'-}^{a,a^*})
 \mid \calF_{u-}^{a,a^*}=h_{u-},D\ge u\right],\qquad u\le t'.
\end{equation}
The death-hazard kernel then becomes
\begin{equation}\label{eq:QDtilde}
\tilde Q_D(u;t)
=\int_u^t\bar Q_D(u;t')\,\dd t'
=\EE^{a,a^*}\left[
 \int_u^t I(D\ge v)\lambda^a(v)\,\dd v
 \mid\calF_{u-}^{a,a^*},D\ge u\right].
\end{equation}
It is the expected future recurrent-event burden that would be lost if death
occurred at $u$, which explains the negative death-martingale correction in
the EIF.

The recurrent-event kernel must also allow an event at $u$ to change the
future history. Specifically, the second term of (\ref{eq:eifF-DN}) can be written as 
$\int_0^t W(u)\,\tilde Q_N(u;t)\,\dd M_N(u) = \int_0^t \calJ(u;t)\,dM_N(u)$,
where
\begin{align}  \label{eq:J}
\calJ(u;t)
&=
\EE\left[
\int_{[u,t]} W(v)\,\dd N(v)
\;\middle|\;
\mathcal F_{u-},\,\dd N(u)=1
\right]
-
\EE\left[
\int_{[u,t]} W(v)\,\dd N(v)
\;\middle|\;
\mathcal F_{u-},\,\dd N(u)=0
\right]. 
\end{align}
This formulation implies that
\begin{align}\label{eq:QN}
\widetilde Q_N(u;t)
=
& \frac{1}{W(u)}
\Bigg[
\EE\left\{
\int_{[u,t]} W(v)\,\dd N(v)
\mid \mathcal F_{u-},\,\dd N(u)=1
\right\}\\
& \qquad \qquad -
\EE\left\{
\int_{[u,t]} W(v)\,\dd N(v)
\mid \mathcal F_{u-},\,\dd N(u)=0
\right\}
\Bigg].
\end{align}

For a fixed horizon $t$, the variance of the EIF is the nonparametric efficiency bound. Its decomposition also shows which part of the data-generating process drives uncertainty.
As Theorem~\ref{thm:eif-F} decomposes the EIF into orthogonal pieces,
then, the nonparametric efficiency bound for regular estimation of $F_{a,a^*}(t)$ becomes
\begin{equation}\label{eq:var-eifprod}
\sigma_F^2(t)=\EE\bigl[\varphi_F(O;t)^2\bigr]=\langle\varphi_F,\varphi_F\rangle_{L^2(P)}.
\end{equation}
Hence, the It\^o isometry further gives the concrete form
\begin{align}\label{eq:var-decomp}
\sigma_F^2(t) ={}& \var\bigl(\tilde Q_0(t)\bigr)
+ \sum_{s=1}^{[t]}\sum_{\ell\in\{R,M,L\}}\var\bigl(\varphi_\ell^{s}(O;t)\bigr) \notag\\
&{}+ \EE\int_0^t \{W(u)\tilde Q_D(u;t)\}^2Y(u-)\alpha^a(u)\,\dd u
+ \EE\int_0^t \{W(u)\tilde Q_N(u;t)\}^2Y(u-)\lambda^a(u)\,\dd u,
\end{align}
where the three visit variances are the second moments of the corresponding summands in~\eqref{eq:eifF-2}--\eqref{eq:eifF-4}.

\section{Doubly robust estimation}\label{sec:dr}
The identification formulas (Proposition~\ref{thm:F-id} and Proposition~\ref{prop:ipw-F}) suggest two routes for estimation. The $Q$-recursive regression forecasts the remaining recurrent-event burden through the visit regressions, deaths, and recurrent-event intensities.
The IPW route transports the observed data to the hybrid stochastic-intervention regime $(a,a^*)$ via weights for treatment, censoring, the mediator law, and pre-mediator history.
The EIF combines the two routes so that first-order bias cancels when either assembled nuisance system is consistently estimated. We first make this cancellation precise and then introduce the cross-fitted algorithm.

Throughout this section, we work with the estimating function
\begin{align}
\label{eq:Phi-def-pop}
\Phi_F(O;t,\eta) = \tilde Q_0(t) + \calA_{\mathrm{vis}}(O;t,\eta) + \calA_D(O;t,\eta) + \calA_N(O;t,\eta),
\end{align}
where $\calA_{\mathrm{vis}},\calA_D,\calA_N$ are the augmentation terms in lines~\eqref{eq:eifF-2}--\eqref{eq:eifF-DN} with $\calA_{\mathrm{vis}}$ being the sum of lines~\eqref{eq:eifF-2}--\eqref{eq:eifF-4}, and $\eta$ collects all nuisances.
At the truth, $\EE[\Phi_F(O;t,\eta_0)]=F_{a,a^*}(t)$, and the centered EIF takes the form
\[
\varphi_F(O;t)=\Phi_F(O;t,\eta_0)-F_{a,a^*}(t).
\]

\paragraph{Observed-data fitted residuals and score.}
For a nuisance fit $\hat\eta$, define the residuals used to evaluate the observed-data score by
\begin{align}
\dd\hat M_D(u)
&=\dd\Nobs_D(u)-Y(u-)\hat\alpha^a(u)\,\dd u,\label{eq:fitted-obs-residuals}\\
\dd\hat M_N(u)
&=\dd\Nobs(u)-Y(u-)\hat\lambda^a(u)\,\dd u.\notag
\end{align}
For $s \leq [t]$, let
\[
W_R^s=V^s\Pi_{s-1},\qquad W_M^s=V^{*s}\omega_s(H_s^M),
\qquad W_L^s=V^s\Pi_s,
\]
and define their fitted versions by replacing every nuisance component with its training-sample fit.
Define $\hat W(u)$ analogously by replacing the nuisance components of $W(u)$ in~\eqref{eq:W} by their training-sample fits.

Let $\hat\eta$ denote the collection of nuisance functions fitted on the training sample.
The observed-data fitted estimator takes the form
\begin{align}
\Phi_F(O;t,\hat\eta)
={}&\hat{\tilde Q}_0(t)
+\sum_{s=1}^{[t]}\hat W_R^s
  (\hat{\tilde Q}_M^s-\hat{\tilde Q}_R^s)
+\sum_{s=1}^{[t]}\hat W_M^s
  (\hat{\tilde Q}_L^s-\hat{\tilde Q}_M^s)\notag\\
&+\sum_{s=1}^{[t]}\hat W_L^s
  (\hat{\tilde Q}_{\notY}^s-\hat{\tilde Q}_L^s)
-\int_0^t\hat W(u)\hat{\tilde Q}_D(u;t)
  \,\dd\hat M_D(u)\notag\\
&+\int_0^t\hat W(u)\hat{\tilde Q}_N(u;t)
  \,\dd\hat M_N(u).
\label{eq:Phi-def}
\end{align}
Write $\calA_{\mathrm{vis}}(O;t,\hat\eta)$ for the sum of the three visit terms in~\eqref{eq:Phi-def}, and $\calA_D(O;t,\hat\eta)$ and $\calA_N(O;t,\hat\eta)$ for its negative death-residual and positive recurrent-residual integrals, respectively.

The bias decomposition then becomes $\EE[\Phi_F(O;t,\hat\eta)]-F_{a,a^*}(t)$.
For cross-fitting, let $\hat\eta_{-k(i)}$ denote nuisance estimates trained without the fold containing observation $i$.
The bias of the cross-fitted score is the conditional population drift
\[
\mathsf{Drift}_{n,k}(t)=\EE\bigl\{\Phi_F(O;t,\hat\eta_{-k})-\Phi_F(O;t,\eta_0)\bigr\},
\]
the expectation being over a fresh observation $O$ with the trained nuisances held fixed.

\subsection{Bias decomposition and double robustness}
\label{sec:dr-F}
Following the notations above, for each nuisance $X$, we write $\Delta X=X-\hat X$. 
We first define the following second-order bias terms, which will later be shown to dominate in $\mathsf{Drift}_{n,k}(t)$.
Collect the estimation errors into the visit-level mixed-bias term and define
\begin{equation}
\mathsf B_{\mathrm{vis}}(\hat\eta;t)
=\sum_{s=1}^{[t]}\EE\bigl[
\Delta W_R^s(\Delta\tilde Q_M^s-\Delta\tilde Q_R^s)
+\Delta W_M^s(\Delta\tilde Q_L^s-\Delta\tilde Q_M^s)
+\Delta W_L^s(\Delta\tilde Q_{\notY}^s-\Delta\tilde Q_L^s)\bigr]
\label{eq:Bvis-exact}
\end{equation}
and, for predictable $f$, we denote $\|f\|_{\mathsf R,t}^2
=\EE\int_0^t f(u)^2Y(u-)\,\dd u$.
The aggregate errors are
\begin{align}
\mathcal E_{\mathrm{wt}}^2
&=\sum_{s=1}^{[t]}\bigl(
\|\Delta W_R^s\|_2^2+\|\Delta W_M^s\|_2^2
+\|\Delta W_L^s\|_2^2\bigr)
+\|\Delta W\|_{\mathsf R,t}^2,\label{eq:Ewt}\\
\mathcal E_{\mathrm{dyn}}^2
&=\sum_{s=1}^{[t]}\bigl(
\|\Delta\tilde Q_M^s-\Delta\tilde Q_R^s\|_2^2
+\|\Delta\tilde Q_L^s-\Delta\tilde Q_M^s\|_2^2
+\|\Delta\tilde Q_{\notY}^s-\Delta\tilde Q_L^s\|_2^2\bigr)\notag\\
&\hspace{2em}+\|\Delta\alpha^a\|_{\mathsf R,t}^2
+\|\Delta\lambda^a\|_{\mathsf R,t}^2.
\label{eq:Edyn}
\end{align}
Throughout, expectations are conditional on the training sample. 
For fold $k$, $\mathcal E_{\mathrm{wt},k}$ and
$\mathcal E_{\mathrm{dyn},k}$ denote~\eqref{eq:Ewt} and~\eqref{eq:Edyn}, respectively, with every fitted nuisance taken from $\hat\eta_{-k}$.

Conditional on the training sample, the fitted nuisances are treated as fixed functions. By construction, $\hat W_R^s$, $\hat W_M^s$, and $\hat W_L^s$ are measurable with respect to $H_s^R$, $H_s^M$, and $H_s^L$. Additionally, the continuous-time weights and kernels are constructed predictably from pre-event histories, and $\hat\alpha^a$ and $\hat\lambda^a$ are nonnegative predictable working rates on every target-reachable uncensored history.
The next condition states explicitly the boundedness used in the proof.
\begin{condition}[Fitted-function regularity]\label{cond:dr-reg}
Conditional on the training sample, $\mathcal E_{\mathrm{wt}}$ and $\mathcal E_{\mathrm{dyn}}$ are finite, and for a finite constant $C_Q$ not depending on $n$, $\|\hat{\tilde Q}_D\|_\infty\vee \|\hat{\tilde Q}_N\|_\infty\le C_Q$.
\end{condition}

\subsection{Coherent outcome-dynamics construction}
In this section, we demonstrate an explicit connection between outcome and dynamics models, showing that, at the population level, they are driven by a shared forecast of the remaining event burden $\calV$ at different points along the process.
We first consider the population-level forecast defined as follows.
\begin{align}\label{eq:pop-V}
\calV(u;t,h_u)
=\EE^{a,a^*}\left[
  \Nstar(t\wedge D)-\Nstar(u\wedge D)
  \mid \calF_u^{a,a^*}=h_u,\ D\ge u
\right],
\end{align}
which quantifies the forecast at time $u$ of the counts of recurrent events in the time interval $(u,t]$.
Let $h_{u-}\oplus_Nu$ denote the history obtained
by inserting one recurrent-event jump at $u$, and set
\begin{equation}
\delta_N \calV(u;t,h_{u-})
=\calV(u;t,h_{u-}\oplus_Nu)-\calV(u-;t,h_{u-}).
\label{eq:delta-pop-V}
\end{equation}
Recall the term $\calJ(u;t)$ in \eqref{eq:J}, which can be written as
\begin{align}  
\calJ(u;t)
& = W(u) \bigg[
1+
\EE_P\left\{
\int_{(u,t]}\frac{W(v)}{W(u)}\dd N(v)
\mid\mathcal F_{u-},\dd N(u)=1
\right\}\\
& \qquad\qquad -
\EE_P\left\{
\int_{(u,t]}\frac{W(v)}{W(u)}\dd N(v)
\mid\mathcal F_{u-},\dd N(u)=0
\right\}
\bigg]. 
\end{align}
Then, we have the following explicit forms for $\calV$ functions defined above.
\begin{align*}
\EE_P\left[
\int_{(u,t]} \frac{W(v)}{W(u)}\, \dd N(v)
\;\middle|\; \mathcal F_{u-},\, \dd N(u)=1
\right]
&=
\mathcal V\left(u;t,h_{u-}\oplus_{N} u\right),
\\
\EE_P\left[
\int_{(u,t]} \frac{W(v)}{W(u)}\, \dd N(v)
\;\middle|\; \mathcal F_{u-},\, \dd N(u)=0
\right]
&=
\mathcal V\left(u-;t,h_{u-}\right).
\end{align*}
With the notations above, the following lemma holds for population-level functions.
\begin{lemma}\label{lem:coherence}
Under Assumptions~\ref{a:consist}-\ref{a:process}, it holds that
\begin{align}
\tilde Q_0(t)&=\calV(0;t), &
\tilde Q_R^s(t)&=\calV(t_s-;t), &
\tilde Q_{\notY}^s(t)&=\calV(t_s;t), \label{eq:true-forecast-boundaries}\\
\tilde Q_D(u;t)&=\calV(u-;t), &
W(u)\tilde Q_N(u;t)&=W(u)\{1+\delta_N \calV(u;t)\}. \label{eq:true-forecast-kernels}
\end{align}
\end{lemma}

Lemma~\ref{lem:coherence} expresses the population boundary values and event kernels through a common forecast.
We next construct their fitted counterparts.

To construct fitted analogues, let $j=[u]$ and $b_j=t_{j+1}\wedge t$.  Conditional on the training sample, suppose $\hat\alpha^a$ and $\hat\lambda^a$ induce the working hazard and intensity for the uncensored recurrent-event/death path on $(u,b_j]$.
With $\hat{\tilde Q}_R^{[t]+1}(t)=0$, define recursively
\begin{align}
\hat \calV(u;t,h_u)
=\hat\EE_{u,h_u}\Bigl[
\Nstar(b_j\wedge D)-\Nstar(u\wedge D)
+I(t_{j+1}\le t,D\ge t_{j+1})
\hat{\tilde Q}_R^{j+1}(t)
\Bigr].
\label{eq:working-V}
\end{align}
The expectation $\hat\EE_{u,h_u}$ is under this explicitly specified working full-data distribution, conditional on the uncensored history $h_u$ and survival to $u$.
Accordingly, we can define
\[
\delta_N\hat \calV(u;t,h_{u-})
=\hat \calV(u;t,h_{u-}\oplus_Nu)-\hat \calV(u-;t,h_{u-}).
\]
Given the compatibility of the underlying true models stated in Lemma~\ref{lem:coherence}, when fitting working models, we impose the following constraints on the outcome and event-rate models. 
\begin{align}\label{cond:compat}
\hat{\tilde Q}_0(t)&=\hat \calV(0;t),&
\hat{\tilde Q}_R^s(t)&=\hat \calV(t_s-;t),&
\hat{\tilde Q}_{\notY}^s(t)&=\hat \calV(t_s;t),\\ 
\hat{\tilde Q}_D(u;t)&=\hat \calV(u-;t),&
\hat{\tilde Q}_N(u;t)
&=1+\delta_N\hat \calV(u;t). 
\end{align}
Here, $\hat\calV(t;t) = 0$ and $\hat \calV=0$ after death.
This constraint links the fitted boundary values and event kernels to the recurrence and death models via a single working forecast.
In other words, estimated outcome models, weight models, and continuous-time intensities jointly form a working joint distribution, and~\eqref{cond:compat} specifies how to obtain kernel functions from this working distribution.
These identities provide the cancellation used in the double-robustness result in Theorem~\ref{thm:dr-F}.

Related compatibility restrictions on sequential outcome regressions are discussed by \citet[Section~5.1]{murphy2001marginal}, and \citet{babino2019multiple} construct compatible mean models through a likelihood parameterization.
In continuous time, \citet{rytgaard2022continuous} construct fitted conditional expectations and intensities that are compatible with a common working distribution.
For recurrent events, \citet{rytgaard2025recurrent} compute conditional expectations of future event counts and the corresponding influence-function terms from fitted recurrence and death intensities.
Section~\ref{sec:honest-dr} implements this constraint by backward recursion within each training fold.
We use the fitted event rates to propagate the forecast between visits and the visit regressions to update its boundary values.
Both event kernels are then computed from the same forecast using \eqref{cond:compat}.

\subsection{Double robustness}
With the fitted nuisances and compatibility conditions introduced above, we are ready to present the double-robustness result as follows.
\begin{theorem}[Double robustness]\label{thm:dr-F}
Fix $(a,a^*)$, $t$, and a cross-fitting fold $k$, and condition on its training sample.  Under Assumptions~\ref{a:consist}--\ref{a:process}, Condition~\ref{cond:dr-reg}, and the constraints in~\eqref{cond:compat},
\begin{align}
\mathsf{Drift}_{n,k}(t)
=\mathsf B_{\mathrm{vis}}(\hat\eta_{-k};t)
&+P\int_0^t\Delta W(u)\hat{\tilde Q}_D(u;t)
Y(u-)\Delta\alpha^a(u)\,\dd u\notag\\
&-P\int_0^t\Delta W(u)\hat{\tilde Q}_N(u;t)
Y(u-)\Delta\lambda^a(u)\,\dd u.
\label{eq:dr-exact}
\end{align}
Moreover, it holds that
\begin{equation}
|\mathsf{Drift}_{n,k}(t)|
\le C_{\mathrm{DR}}\mathcal E_{\mathrm{wt},k}
\mathcal E_{\mathrm{dyn},k},
\qquad C_{\mathrm{DR}}=\max(1,\sqrt2\,C_Q).
\label{eq:dr-bound}
\end{equation}
\end{theorem}
Theorem~\ref{thm:dr-F} characterizes the drift under estimated
nuisance functions.
If $\mathcal E_{\mathrm{wt},k}=O_{\PP}(r_n)$ and $\mathcal E_{\mathrm{dyn},k}=O_{\PP}(s_n)$, then
\[
\mathsf{Drift}_{n,k}(t)=O_{\PP}(r_ns_n).
\]
In particular, if either nuisance system is consistently estimated at rate $r_n\rightarrow 0$, while the error of the other remains bounded in probability, the drift is $O_{\PP}(r_n)$ and hence vanishes.
The drift is $o_{\PP}(n^{-1/2})$ whenever $r_ns_n=o(n^{-1/2})$, and a sufficient condition is that both aggregate errors are $o_{\PP}(n^{-1/4})$.

\subsection{Cross-fitted estimation and inference}
\label{sec:honest-dr}

The product bound suggests a modular implementation: learn the weights forward in visit time, learn the outcome dynamics backward, and evaluate both only on held-out subjects. In particular, the visit-level drift is bilinear in weight errors and regression errors.
Hence, we use separate fitting pipelines for these two systems.
In this section, we leave out the subscript $k$ to denote each fold for simplicity.

\begin{enumerate}[nosep,leftmargin=*]
\item \textbf{Observation and transport weights.} Fit $\hat\pi_b(L_0)$ and $\hat G^C(u\mid A,L_0)$ on each training fold.  For each reached visit, mediator density ratios can be written as
\[
\rho_s(M_s\mid H_s^M)
=\frac{e_{s,a^*}(M_s,H_s^M)\,q_{s,a}(H_s^M)}
       {e_{s,a}(M_s,H_s^M)\,q_{s,a^*}(H_s^M)},
\qquad
\Pi_{s}=\prod_{r=1}^{s}\rho_r(M_r\mid H_r^M),
\]
where $e_{s,b}(m,h)=\PP\{A=b\mid M_s=m,H_s^M=h,Y(t_s-)=1\}$ and $q_{s,b}(h)=\PP\{A=b\mid H_s^M=h,Y(t_s-)=1\}$.  
Section~\ref{sec:riesznet} describes how we can use classification and direct-Riesz methods to directly obtain estimates $\hat \rho_s$.
Then, one can estimate $\hat \omega_s$ from the two weighted history samples defining $(\nu_s,\nu_s^*)$ in~\eqref{eq:WM-def}, after freezing $\hat\Pi_{s-1}$.  

\item \textbf{Outcome dynamics.} 
The outcome-dynamics pipeline proceeds backward.  After fitting
$(\hat\alpha^a,\hat\lambda^a)$, we set $\hat \calV(t;t)=0$ and, for $s=[t],[t]-1, \cdots, 1$,
propagate the next boundary through the intervisit interval to obtain
$\hat{\tilde Q}_{\notY}^s(t)$.  At visit $s$, we fit
$\hat{\tilde Q}_L^s$, $\hat{\tilde Q}_M^s$, and
$\hat{\tilde Q}_R^s$ in that order as in
\eqref{eq:QL}-\eqref{eq:QR}, then reuse the stored
$\hat{\tilde Q}_R^s$ as the boundary for the preceding interval.  Once the
recursion reaches baseline, the remaining quantities are direct readouts
of the same forecast:
\begin{align}
\hat{\tilde Q}_0(t)=\hat \calV(0;t),\quad \hat{\tilde Q}_D(u;t)=\hat \calV(u-;t),\quad \hat{\tilde Q}_N(u;t)
=1+\delta_N\hat \calV(u;t).
\label{eq:sim-coherent-readouts}
\end{align}
Thus the boundary and event-kernel functions are not fitted independently. 
This preserves the structural identities in ~\eqref{cond:compat}.

\item \textbf{Cross-fitted one-step estimator.}
For observation $i$ in held-out fold $k(i)$, let
\[
\hat\Phi_i(t)=\Phi_F\{O_i;t,\hat\eta_{-k(i)}\},
\]
where the continuous-time terms use
\begin{align*}
\dd\hat M_{D,i}(u)
&=\dd\Nobs_{D,i}(u)-Y_i(u-)\hat\alpha^a_{-k(i)}(u)\,\dd u,\\
\dd\hat M_{N,i}(u)
&=\dd\Nobs_i(u)-Y_i(u-)\hat\lambda^a_{-k(i)}(u)\,\dd u.
\end{align*}
The one-step estimator and fitted-EIF variance take the form
\begin{align}\label{eq:full-dr-estimator}
\hat F_{a,a^*}(t)
=\frac1n\sum_{i=1}^n\hat\Phi_i(t) , \qquad \hat\sigma_F^2(t)
=\frac1n\sum_{i=1}^n\{\hat\Phi_i(t)-\hat F_{a,a^*}(t)\}^2.
\end{align}
The estimated pointwise standard error is $\hat\sigma_F(t)/\sqrt n$.
The corresponding two-sided $100(1-\gamma)\%$ Wald interval is then
$\hat F_{a,a^*}(t)\pm z_{1-\gamma/2}\hat\sigma_F(t)/\sqrt n$.
\end{enumerate}

\subsubsection{Learning the transport weights}\label{sec:riesznet}
We consider two routes that avoid multivariate conditional-density estimation.  Conditional density-ratio classification (CDR) uses the treatment-odds identity in the first item above.  Direct Riesz learning instead estimates the function that satisfies the relevant transport moment equation.

\paragraph{Conditional density-ratio classification (CDR).}
CDR turns the estimation of density ratio into a classification problem \citep{sugiyama2012density,miles2020semiparametric}. 
Concretely, at each visit $s$, we restrict the training data to subjects with $Y(t_s-)=1$ and use their observed treatment $A\in\{0,1\}$ as the class label. A classifier using $(M_s,H_s^M)$ as features yields $\hat e_{s,b}(m,h)=\widehat{\PP}(A=b\mid M_s=m,H_s^M=h,Y(t_s-)=1)$, whereas a second classifier using only $H_s^M$ yields $\hat q_{s,b}(h)=\widehat{\PP}(A=b\mid H_s^M=h,Y(t_s-)=1)$.
The resulting held-out class probabilities are substituted into
\[
\hat\rho_s(m,h)
=
\frac{\hat e_{s,a^*}(m,h)\hat q_{s,a}(h)}
     {\hat e_{s,a}(m,h)\hat q_{s,a^*}(h)}.
\]
Both classifiers are trained within each training fold and evaluated on held-out observations.

\paragraph{Direct Riesz learning.}
For each visit $s$, the per-visit density ratio $\rho_s(M_s\mid H_s^M)=g_s^{a^*}(M_s\mid H_s^M)/g_s^a(M_s\mid H_s^M)$ plays the role of the Riesz representer.  Concretely, it obeys the per-visit duality
\begin{equation}\label{eq:rn-duality-pervisit}
\EE\bigl[\rho_s(M_s\mid H^M_s)\,f(M_s,H^M_s)\bigm| H^M_s,A=a, Y(t_s-)=1\bigr]\;=\;\EE\bigl[f(M_s,H^M_s)\bigm| H^M_s,A=a^*,Y(t_s-)=1\bigr],
\end{equation}
and is the Riesz representer for the linear functional $f\mapsto\EE[m^*(O;f)]$ with
\begin{equation}\label{eq:rn-mstar}
m^*(O;f)\;=\;\frac{I(A=a^*)Y(t_s-)}{q_{s,a^*}(H^M_s)}\,f(M_s,H^M_s).
\end{equation}
The population loss suggests the following flexible estimator \citep{chernozhukov2022rieszdml}:
\begin{equation}\label{eq:rn-loss-pervisit}
\hat\rho_s\;=\;\arg\min_{\rho\in\calH}\;\Pn\left[\frac{I(A=a)Y(t_s-)}{q_{s,a}(H^M_s)}\,\rho(M_s,H^M_s)^2\;-\;2\,m^*(O;\rho)\right].
\end{equation}
In a feasible training-fold loss, $q_{s,b}$, $G^C$, and the quantities entering $m^*$ are replaced by their training-fold estimates.  The function class $\calH$ may be chosen flexibly, and we specify the choice of $\calH$ in each simulation setting in Section~\ref{sec:sim-fb}.

The history-transport weight $\omega_{s}=\dd\nu_{s}/\dd\nu^*_{s}$ in~\eqref{eq:WM-def} is itself a Riesz representer: by the identities~\eqref{eq:WM-identities}, it is the unique $H^M_{s}$-measurable function obeying the duality
\begin{equation}\label{eq:rn-duality-omega}
\EE\bigl[V^{*s}\,\omega_{s}(H^M_{s})\,h(H^M_{s})\bigr]\;=\;\EE\bigl[V^{s}\Pi_{s-1}\,h(H^M_{s})\bigr],\qquad\forall\,H^M_{s}\text{-measurable }h.
\end{equation}
It is therefore the representer for the linear functional $h\mapsto\EE[V^{s}\Pi_{s-1}h]$ under the $V^{*s}$-weighted inner product, and we estimate it by minimizing the matched Riesz loss
\begin{equation}\label{eq:rn-loss-omega}
\hat\omega_{s}\;=\;\arg\min_{r\in\calH}\;\Pn\left[V^{*s}\,r(H^M_{s})^2\;-\;2\,V^{s}\Pi_{s-1}\,r(H^M_{s})\right],
\end{equation}
which is uniquely minimized at $r=\omega_{s}$ when the empirical distribution is replaced by the true distribution $\PP$.

%% file: assumptions.tex
\subsection{Assumptions}\label{sec:assump}

With the notations and estimand defined above, we are now ready to introduce the following assumptions required for identification and later.
To simplify notations, when conditional on the absence of censoring, we write $(R_s,M_s,L_s)=(R_s^{\mathrm{full}},M_s^{\mathrm{full}},L_s^{\mathrm{full}})$.

\begin{assumption}[Consistency]\label{a:consist}
For every $b\in\{0,1\}$, on $\{A=b\}$ the latent uncensored variables agree with the fixed-mediator-path counterfactuals along the realized full-data mediator path.  In particular, at every visit reached alive,
$R_s=R_s^{b,\bar M_{s-1}},
L_s=L_s^{b,\bar M_s}$. Moreover, for every $t\in[0,\tau]$ and every fixed path $\bar m$ agreeing with
$\bar M$ at the visits reached alive before $t$,
$I(D\ge t)=I(D^{b,\bar m}\ge t)$,
$\Nstar(t\wedge D)=\Nstar^{b,\bar m}(t\wedge D^{b,\bar m})$, and $\Nstar(t \wedge D) = N^b(t)$ on $\{A = b\}$.
\end{assumption}

\begin{assumption}[Baseline exchangeability]\label{a:exch-a}
For each $b\in\{0,1\}$, the joint collection of fixed-mediator-path response counterfactuals is independent of $A$ conditional on $L_0$, i.e.,\\
$\bigl\{R^{b,\bar m_{s-1}}_s,L^{b,\bar m_{s}}_s,\Nstar^{b,\bar m}(\cdot),D^{b,\bar m}\bigr\}
\;\indep\; A \mid L_0$. Moreover, $\EE[N^b(t) \mid A=b, L_0] = \EE[N^b(t) \mid L_0]$.
\end{assumption}

To introduce the following sequential exchangeability, define the full pre-mediator history $H_s^{M,\mathrm{full}}$, which contains $L_0$, the past full-data visit variables, the current $R_s^{\mathrm{full}}$, the recurrent-event history
$\{\Nstar(u\wedge D):0\le u<t_s\}$, and the death indicator $I(D<t_s)$.
Its censoring indicator is fixed at zero.
On $\{Y(t_s-)=1\}$ it agrees with the recorded history $H_s^M$.
\begin{assumption}[Sequential mediator exchangeability]
\label{a:exch-m}
For each treatment arm $b\in\{0,1\}$, visit $s\in\{1,\ldots,K\}$, and fixed mediator path $\bar m_{s:K}=(m_s,\ldots,m_K)$, set $\widetilde m = (\bar M_{s-1}^{\mathrm{full}},\bar m_{s:K})$, where $\widetilde m_r$ denotes this path through visit $r$.
We assume
\[
\begin{aligned}
\Bigl\{
&L_s^{b,\widetilde{m}_s},
\bigl(R_r^{b,\widetilde{m}_{r-1}},
      L_r^{b,\widetilde{m}_r}\bigr)_{r=s+1}^{K},
D^{b,\widetilde{m}},
\Nstar^{b,\widetilde{m}}(\cdot)
\Bigr\} \; \indep \; M_s^{\mathrm{full}}
\;\bigm|\;
H_s^{M,\mathrm{full}},\,A=b,\,D\ge t_s .
\end{aligned}
\]
\end{assumption}

Assumption~\ref{a:exch-a} is the usual absence of unmeasured baseline treatment--outcome confounding.  
Assumption~\ref{a:exch-m} requires that, given $H_s^{M,\mathrm{full}}$, within each treatment arm and among those alive at visit $s$, $M_s^{\mathrm{full}}$ is independent of the current and future response counterfactuals under mediator paths fixed from visit $s$ onward.

\begin{assumption}[Independent censoring]\label{a:cens}
Conditional on $(A,L_0)$, $C$ is independent of the latent full-data path
$(\Nstar(\cdot),D,\bar R_K,\bar M_K,\bar L_K)$.  On $[0,\tau)$, its
conditional survivor $G^C(\cdot\mid A,L_0)$ is absolutely continuous.
\end{assumption}

\begin{assumption}[Overlap and weight moments]\label{a:pos}
The following hold for every relevant visit and
time:
\begin{enumerate}[label=(\roman*),nosep,leftmargin=*]
\item there is $\delta_A>0$ such that
the propensity scores $\min_{b\in\{a,a^*\}}\pi_b(L_0)\ge\delta_A$ almost surely;
\item for every target-reachable history $h$,
$g_s^a(m\mid h)=0$ implies $g_s^{a^*}(m\mid h)=0$ for every $m$;
\item for some $\eta>0$, the corresponding mediator likelihood products, history Radon--Nikodym derivatives, and continuous-time transport derivatives (to be defined in Sections~\ref{sec:F-ipw} and \ref{sec:eif-F}) have finite $(2+\eta)$ moments;
\item there is $\delta_C>0$ such that
$\inf_{0\le u\le\tau,\,b\in\{a,a^*\}}G^C(u\mid b,L_0)\ge\delta_C$
almost surely.
\end{enumerate}
\end{assumption}

\begin{assumption}[Event-process regularity]\label{a:process}
\begin{enumerate}[label=(\roman*),nosep,leftmargin=*]
\item For each arm $b$, $\alpha^b$ and $\lambda^b$ are nonnegative,
$\calF_{u-}^{\mathrm{full}}$-predictable, and uniformly bounded on
$[0,\tau]$.  The compensators of $I(D\le u)$ and
$\Nstar(u\wedge D)$ are, respectively,
$\int_0^uY_D(v-)\alpha^b(v)\,\dd v$ and
$\int_0^uY_D(v-)\lambda^b(v)\,\dd v$ in arm $b$.
\item Under the full-data law and every regime $P^{a,a^*}$, the recurrent-event and death-indicator counting processes are simple and nonexplosive.  Together with the censoring-indicator process, they have no common jumps.
\item The conditional-value kernels defined in Section~\ref{sec:eif-F} admit predictable versions that satisfy the corresponding jump identities and, after weighting, are square-integrable with respect to the relevant event compensators.
\end{enumerate}
\end{assumption}

The absolute-continuity conditions in Assumptions~\ref{a:cens} and~\ref{a:process}(i) imply that none of the recurrent-event, death, or censoring processes jumps at a scheduled visit time. Conditional independent censoring also rules out simultaneous jumps involving censoring.

More broadly, Assumption~\ref{a:pos} requires the treatment arms, mediator values, target-reachable histories, and uncensored risk sets needed to construct the regime $(a,a^*)$ to be represented in the observed data, and also controls the tail of the resulting transport weights. Assumption~\ref{a:process} provides the continuous-time regularity needed to combine scheduled visits with continuously evolving events. 
In short, Assumption~\ref{a:pos} makes the intervention regime learnable from the observed data, whereas Assumption~\ref{a:process} ensures that the continuous-time martingale calculations are well-defined.

%% file: simu.tex
\section{Simulation}
\label{sec:sim-fb}
In this section, we use numerical simulations to demonstrate the effectiveness of our method by analyzing the finite-sample bias of the estimators, evaluating its robustness under misspecification, and examining how recurrent-event feedback and unobserved shared frailty affect estimation.  
We compare the backward $Q$-recursion, inverse probability-weighted (IPW), and cross-fitted EIF one-step estimators.  
For comparisons, the transport ratios are learned by either conditional density-ratio classification (CDR) or direct Riesz estimation. In this section, we present results with direct Riesz estimation, and results with CDR are deferred to Appendix~\ref{sec:app-simu}.

\subsection{Data-generating mechanisms}

There are two scheduled visits, $t_1=1$ and $t_2=2$, and administrative follow-up ends at $\tau=3$.  
No death or recurrence occurs before the first visit.  
In each setting, events on $(1,2)$ enter the second-visit history and affect subsequent variables and rates. We also consider a setting that includes an unobserved, bounded frailty.
We use $F_{1,0}(3)$ in each setting as our target.

\paragraph{Baseline and transport innovations.}
For a scalar $x$, write $[x]_{[\ell,u]}=\min\{u,\max\{\ell,x\}\}$ for clipping to $[\ell,u]$ and $x_+=\max\{x,0\}$ for the positive part.
We draw $X_0 \sim N(0,1)$, $L_0=[X_0]_{[-2.5,2.5]}$, and $\PP(A=1\mid L_0)=1/(1+\mathrm{exp}(-0.5L_0))$.
We then define $C=C^\dagger\wedge3$ with $C^\dagger\mid(A,L_0)\sim\mathrm{Exp}\{\gamma_C(A,L_0)\}$ and $\gamma_C(A,L_0)=\exp(-3.55+0.12A+0.08L_0)$,
where the exponential distribution is parameterized by its rate and $C^\dagger$ is conditionally independent of the event and visit processes.
To generate transport ratios, we consider the following two scenarios with $P_0$ being uniform on $[-1,1]$.
\begin{itemize}
    \item Truncated affine weights with $\kappa=1.2$ and
    \begin{equation}
    \frac{\dd P_\kappa}{\dd P_0}(u)=r_\kappa(u)
    =\frac{(1+\kappa u)_+}{\mathcal Z_\kappa},
    \qquad
    \mathcal Z_\kappa=\frac12\int_{-1}^1(1+\kappa v)_+\,\dd v.
    \label{eq:sim-ramp}
    \end{equation}
    \item Truncated exponential-linear weights with $\kappa=1.4$ and
    \begin{equation}
    \frac{\dd P^{e}_{\kappa}}{\dd P_0}(u)=r^{e}_{\kappa}(u)
    =\frac{e^{\kappa u}}{\mathcal Z^{e}_{\kappa}},
    \qquad
    \mathcal Z^{e}_{\kappa}=\frac12\int_{-1}^{1}e^{\kappa v}\,\dd v
    =\frac{\sinh\kappa}{\kappa}.
    \label{eq:sim-exp-tilt}
    \end{equation}
\end{itemize}

\paragraph{Visit variables.}
At each visit reached alive, variables are generated in the common order
$R_s\to M_s\to L_s$ according to
\begin{equation}
R_s=\mu_{R,s}+E_{R,s},\qquad
M_s=\mu_{M,s}+1.5U_{M,s},\qquad
L_s=\mu_{L,s}+\varepsilon_{L,s},\qquad s=1,2.
\label{eq:sim-visit-framework}
\end{equation}
For subjects alive at $t_2$, let $N_1$ be the recurrent-event count on $(1,2)$ before death, entering the subsequent visits via $B_1=\log(1+N_1)$.  
Concrete forms of linear centers $\mu_{\ell,s}$ with $(\ell,s) \in \{R,M,L\} \times \{1,2\}$ are deferred to Appendix~\ref{sec:app-simu}.
The innovations are conditionally independent and satisfy $E_{R,1}\sim N(0,0.55^2)$, $\varepsilon_{L,s}\sim N(0,0.50^2)$,
\begin{align}
U_{M,s}\mid A&\sim
\begin{cases}P_0,&A=1,\\ P_\kappa,&A=0,\end{cases}
&E_{R,2}\mid A&\sim
\begin{cases}P_\kappa,&A=1,\\ P_0,&A=0.\end{cases}
\label{eq:sim-visit-innovations}
\end{align}
\paragraph{Continuous-time death and recurrence.}
On interval $(t_j,t_{j+1})$, the base death and recurrent-event rates are constant given the history at $t_j$ and take the common form
\begin{equation}
\alpha_j=[\exp(\eta_{D,j})]_{[10^{-4},4]},
\qquad
\lambda_j=[\exp(\eta_{N,j})]_{[10^{-4},4]},\qquad j=1,2.
\label{eq:sim-rate-framework}
\end{equation}
More details on the linear predictors $\eta_{\ell,s}$ with $(\ell,s) \in \{N,D\} \times \{1,2\}$ are deferred to Appendix~\ref{sec:app-simu}.
\paragraph{Frailty model.}
Given the setting-specific frailty $U$, the continuous-time intensities then become
\begin{equation}
Y_D(u-) U \alpha_j
\quad\text{and}\quad
Y_D(u-) U \lambda_j,
\qquad t_j<u<t_{j+1},\quad j=1,2,
\label{eq:sim-continuous-events}
\end{equation}
and recurrence stops at death.  
We first consider a benchmark setting without frailty, i.e., $U \equiv 1$.
In the frailty setting, we draw $U$ from a $\mathrm{Gamma}(\alpha,\beta)$ distribution truncated to $[0,6]$, with $(\alpha,\beta) = (1.6484,1.6459)$.
For $(a,a^*)=(1,0)$, the induced transport ratios are
\begin{equation}
\rho_s=r_\kappa\!\left(\frac{M_s-\mu_{M,s}}{1.5}\right),
\qquad
\omega_1=1,
\qquad
\omega_2=r_\kappa(R_2-\mu_{R,2}).
\label{eq:sim-true-ratios}
\end{equation}
The frailty $U$ is unobserved and therefore is not included in $\calF_{u-}^{\mathrm{full}}$.  In the frailty setting, the structural intensities used by the theory are the history-predictable marginal rates
\[
\alpha^a(u)=\alpha_j\EE(U\mid\calF_{u-}^{\mathrm{full}}),
\qquad
\lambda^a(u)=\lambda_j\EE(U\mid\calF_{u-}^{\mathrm{full}}),
\qquad t_j<u<t_{j+1},
\]
where the conditional mean is computed from the truncated-Gamma posterior given the recurrent-event and survival history.

\begin{table}[!h]
\centering\footnotesize
\begin{tabular}{@{}l p{0.55\textwidth} l@{}}
\toprule
Object & Working model \\
\midrule
$\pi_a(L_0)$                                                 & logistic in $L_0$\\
$G^C(t\mid A,L_0)$                                            & exponential censoring survival with log-rate linear in $(A,L_0)$ \\
$\alpha^a,\lambda^a$                                              & interval-specific log-linear count regression; frailty models multiply these by the posterior mean of $U$ under the truncated-Gamma distribution\\
$\tilde Q_R^s,\tilde Q_M^s,\tilde Q_L^s$ & quadratic polynomial ridge regression of each cumulative remaining-burden value on history, with $A$ dropped from the basis  \\
$\Pi_s$, $\rho_s$ (CDR / RieszNet)                                   & Direct Riesz: truncated-affine readout $\max\{0,\beta_0+\beta^\top x\}$, or, in the exponential-weight settings, the log-linear readout $\exp(\beta_0+\beta^\top x)$ minimizing the same Riesz loss; CDR: weighted-logistic density ratio  \\
$\omega_s(H_s^M)$                                        & fitted by the corresponding CDR or direct-Riesz weighted-measure construction after freezing $\Pi_{s-1}$\\
$V$ and $\tilde Q_0,\tilde Q_D,\tilde Q_N$                                            & coherent readouts of the same backward forecast under the fitted dynamics\\
\bottomrule
\end{tabular}
\caption{Working nuisance estimators used.}
\label{tab:sim-nuisances}
\end{table}

\paragraph{Misspecification grid.}
Working nuisance estimators are shown in Table~\ref{tab:sim-nuisances}.
We vary three nuisance blocks as follows.  
(1) Under dynamics misspecification, both event-rate models retain only $L_0$ and, in the frailty setting, omit the frailty mixture.  
(2) Under weight misspecification, all mediator and history transport ratios $\rho_s$ and $\omega_s$ are set to one, and hence $\Pi_s=1$.  
In the exponential-weight settings, the misspecified weights are instead fitted: each ratio is estimated in the truncated-affine (linear) class using the baseline covariate $L_0$ only, omitting the time-varying history.
(3) Under $M$-node misspecification, each $\tilde Q_M^s$ regression contains only $L_0$. 
For every dynamics or $M$-node specification, we recompute the complete forecast $\hat V$ and all of its boundary and event-kernel readouts, preserving compatibility of the fitted outcome recursion.  
Hence, the five scenarios are: 
\emph{(i)} all nuisance blocks use their full working models; 
\emph{(ii)} the dynamics are misspecified;
\emph{(iii)} the weights are misspecified; 
\emph{(iv)} the $M$-node regressions are misspecified; 
and \emph{(v)} all three blocks are misspecified.
According to Theorem~\ref{thm:dr-F}, scenarios~(i)--(iv) are protected when the retained nuisance block converges to its target, whereas scenario~(v) generally is not.  

\paragraph{Implementation and summaries.}
In each setting, we use five-fold cross-fitting and run 100 replications at each sample size $n\in\{250,500,1000,1500,2000\}$. Truth is estimated by averaging the death-stopped count over 200,000 independent simulated paths under $(a,a^*)=(1,0)$ without censoring.
The five rows of each figure show bias, Monte Carlo variance, mean squared error, coverage using Monte Carlo standard deviations (labeled ``Empirical Coverage''), and coverage using estimated standard errors (labeled ``Coverage'').

In scenarios~(ii) and~(iv), where the dynamics or the $M$-node regressions are misspecified, the one-step correction substantially reduces the plug-in bias.
In scenarios~(i), (ii), and~(iv), both empirical coverage and coverage with fitted-EIF confidence intervals are close to the nominal level, supporting the validity of the proposed inference procedure in these scenarios.
We note that, in scenario (iii) with wrong weight models, although the EIF one-step estimator has shown robustness in terms of small point-estimation error and satisfactory oracle coverage, this does not establish the validity of the fitted-EIF interval, since a misspecified weight model will lead to bias in estimated standard deviation and affect coverage accordingly.

\subsection{Simulation results}\label{sec:results}

\begin{figure}[!ht]
  \centering
  \includegraphics[width=0.75\textwidth]{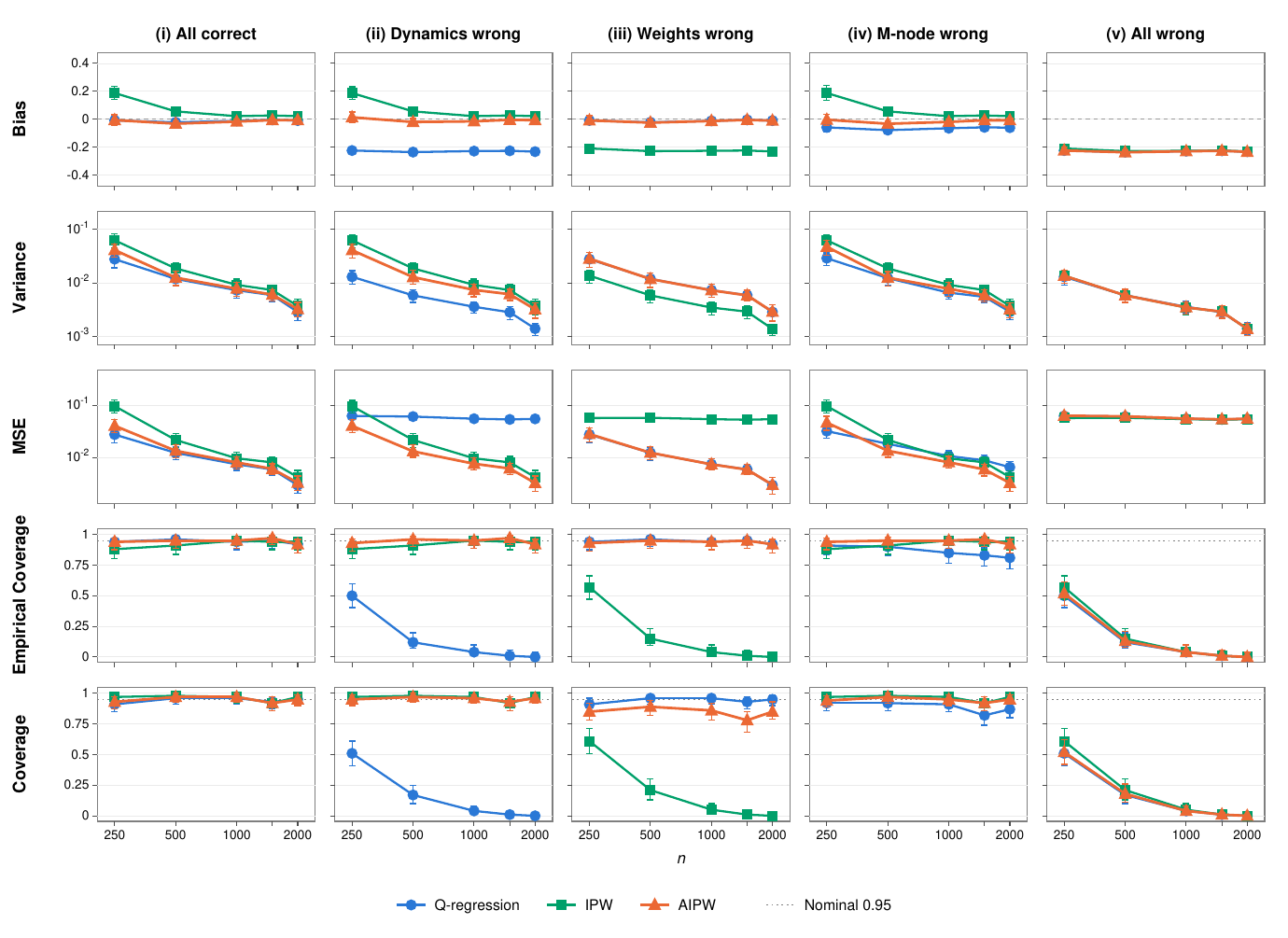}
  \caption{Benchmark DGP (truth $F_{1,0}(3)\approx1.546$, truncated-affine weights): Bias, Variance, MSE, empirical coverage, and fitted-SE coverage of $\widehat F_{1,0}(3)$ versus $n$ across the $5$ scenarios with weight functions estimated via direct Riesz.}
  \label{fig:sim-benchmark}
\end{figure}

\begin{figure}[!ht]
  \centering
  \includegraphics[width=0.75\textwidth]{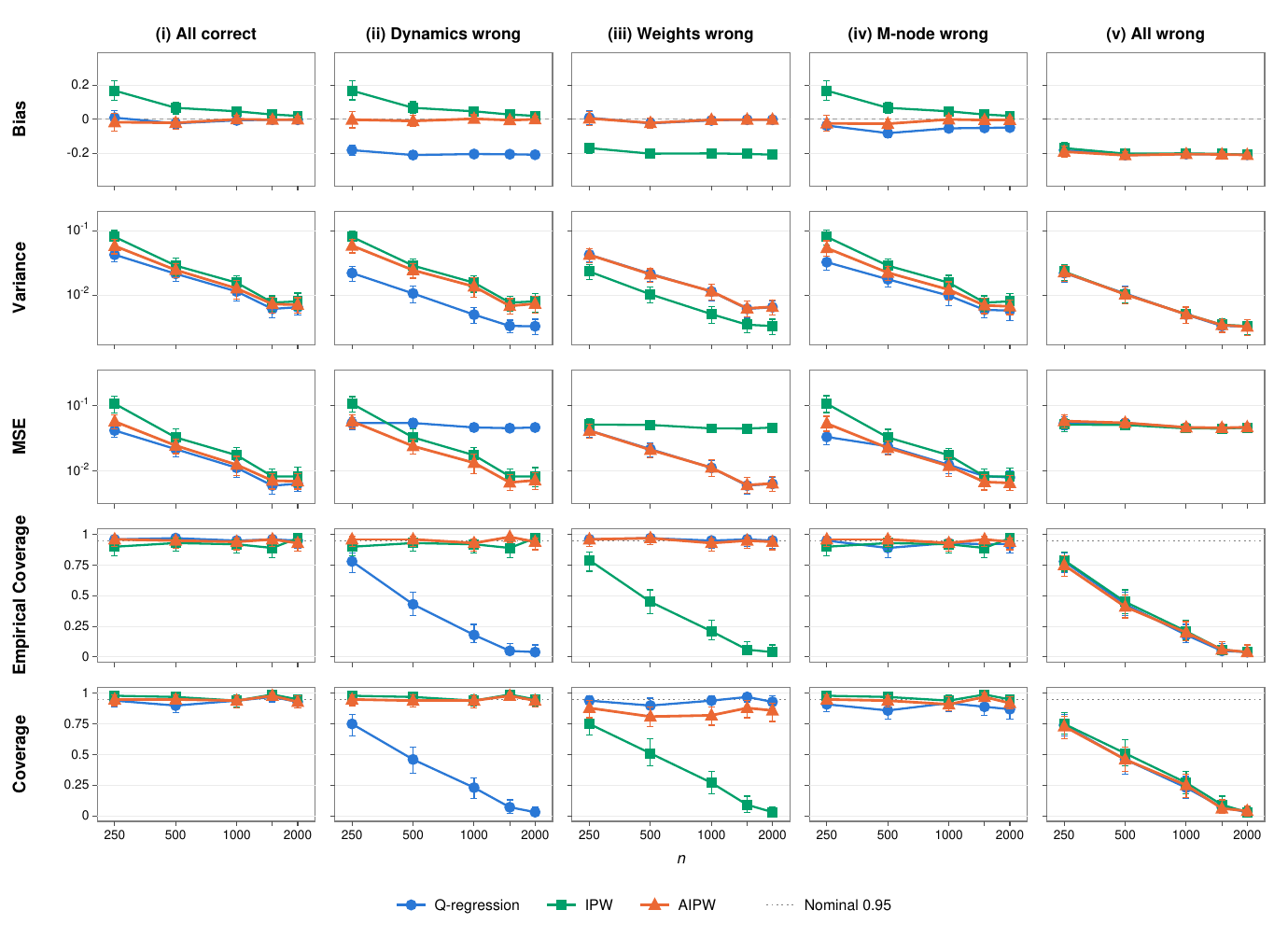}
  \caption{Frailty DGP (frailty variance$=0.6$, truth $F_{1,0}(3)\approx1.461$, truncated-affine weights): Bias, Variance, MSE, empirical coverage, and fitted-SE coverage of $\widehat F_{1,0}(3)$ versus $n$ across the five scenarios with weight functions estimated via direct Riesz.}
  \label{fig:sim-frailty}
\end{figure}

\begin{figure}[!ht]
  \centering
  \includegraphics[width=0.75\textwidth]{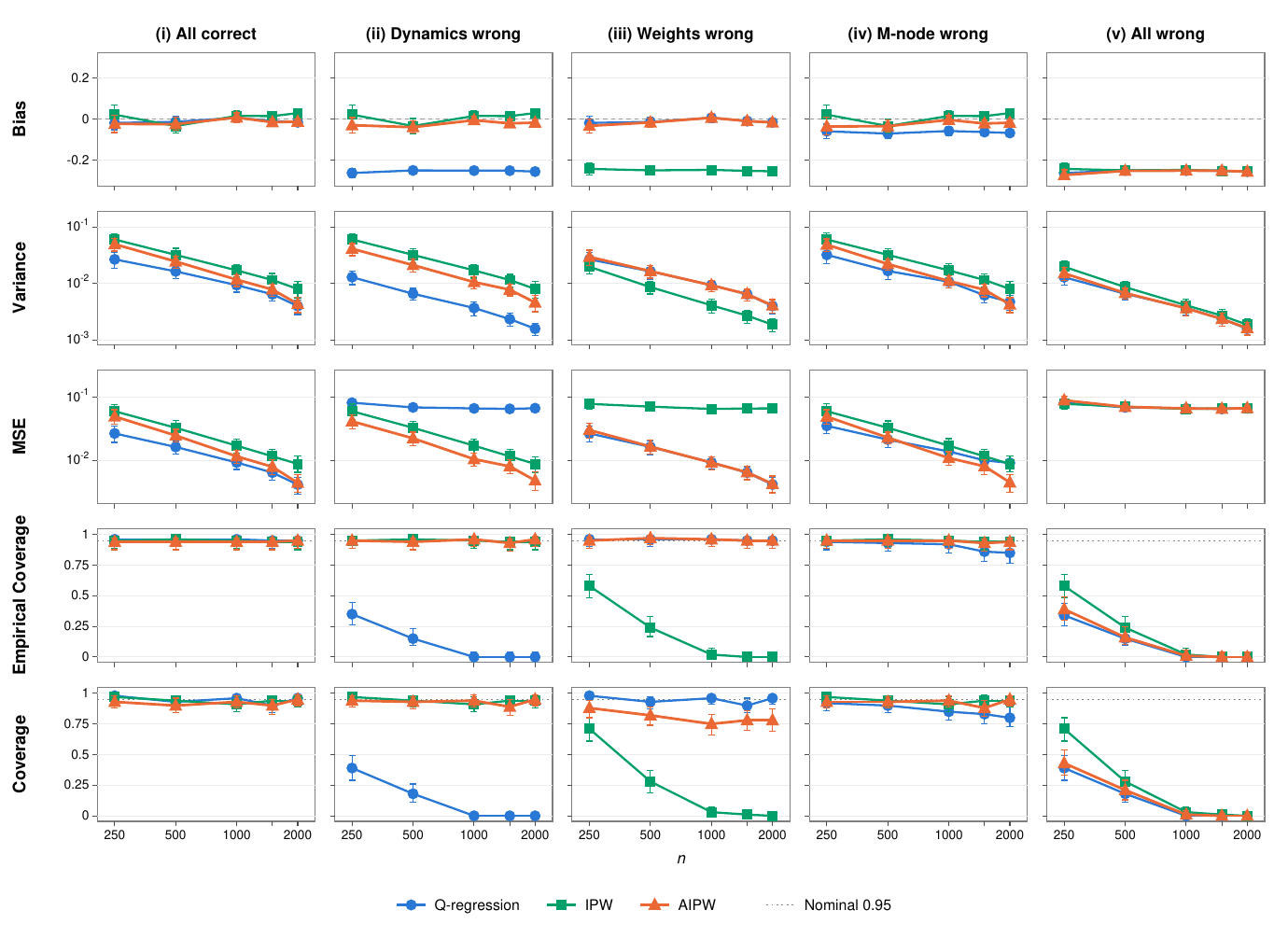}
  \caption{Benchmark DGP (truth $F_{1,0}(3)\approx1.575$, exponential-linear weights): Bias, Variance, MSE, empirical coverage, and fitted-SE coverage of $\widehat F_{1,0}(3)$ versus $n$ across the five scenarios with weight functions estimated via direct Riesz. }
  \label{fig:sim-benchmark-expwt}
\end{figure}

\begin{figure}[ht]
  \centering
  \includegraphics[width=0.75\textwidth]{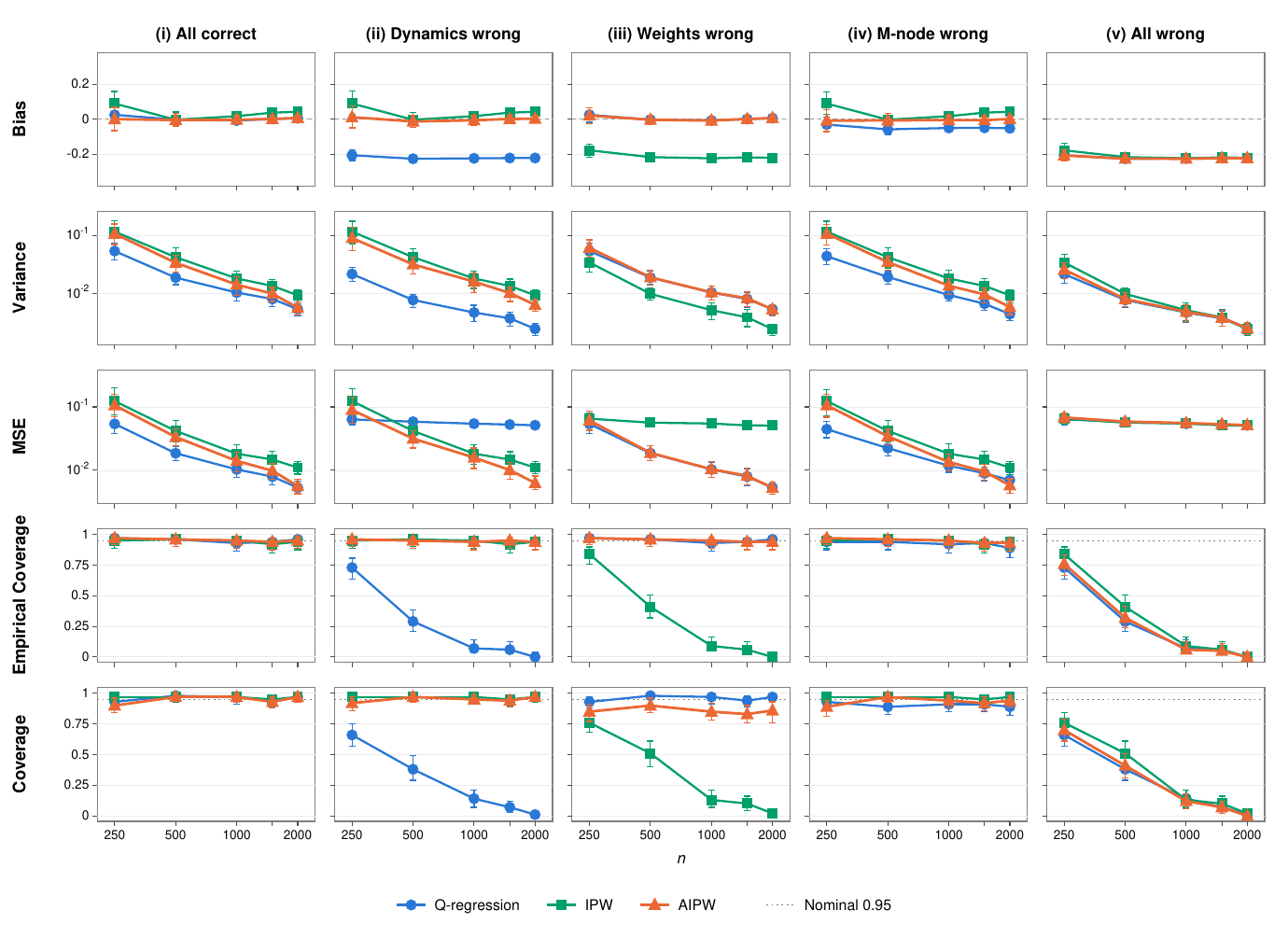}
  \caption{Frailty DGP (frailty variance$=0.6$, truth $F_{1,0}(3)\approx1.479$, exponential-linear weights): Bias, Variance, MSE, empirical coverage, and fitted-SE coverage of $\widehat F_{1,0}(3)$ versus $n$ across the five scenarios with weight functions estimated via direct Riesz. }
  \label{fig:sim-failty-expwt}
\end{figure}

Figures~\ref{fig:sim-benchmark}--\ref{fig:sim-failty-expwt} show results for the four settings with transport weights estimated by direct Riesz learning.
The estimators are labeled $Q$-regression (Proposition~\ref{thm:F-id}), IPW (Proposition~\ref{prop:ipw-F}), and AIPW (the one-step estimator in~\eqref{eq:full-dr-estimator}).
Columns (i)--(v) correspond to the five model specifications described above.
Appendix~\ref{sec:app-simu} reports the corresponding results using CDR.

\paragraph{Full working models (column i).}
All three estimators have absolute bias below $0.05$ for $n\ge1000$.
IPW has the largest variance and shows positive bias at small sample sizes, especially with truncated-affine weights.
$Q$-regression has the smallest variance, followed closely by AIPW at larger sample sizes.

\paragraph{One model component misspecified (columns ii--iv).}
Misspecified event-rate models (ii) produce persistent negative bias in $Q$-regression, while misspecified transport weights (iii) produce the same pattern in IPW.
In these two cases, MSE initially decreases and then levels off, while coverage approaches zero as the sample size increases.
Using only baseline covariates in the outcome regressions at the mediator stage (iv) produces a smaller negative bias in $Q$-regression and a more moderate loss of coverage.
AIPW has an absolute bias below $0.04$ across all three scenarios, with MSE comparable to or lower than that of the full working models.
These findings are consistent with the double robustness established in Theorem~\ref{thm:dr-F}.
For AIPW, coverage based on Monte Carlo standard deviations remains close to the nominal $95\%$ level across columns (i)--(iv).
Coverage using standard errors estimated from the EIF is also close to $95\%$ in columns (i), (ii), and (iv).
Under weight misspecification (iii), this coverage falls to $75\%$--$90\%$ despite AIPW's low bias.

\paragraph{All model components misspecified (column v).}
All three estimators have similar, persistent negative bias, and their MSE levels off as the sample size increases.
Both coverage measures fall toward zero.

\paragraph{Frailty and weight class.}
Estimator variances are generally higher with frailty, while the main bias and coverage patterns remain similar to those in the benchmark settings.
Under the full working models, IPW has about twice the variance of $Q$-regression with exponential-linear weights.
With truncated-affine weights, this ratio falls to about $1.2$--$1.3$ at $n=2000$.

%% file: append.tex
\section{Technical proofs}
\label{sec:proofs}

\subsection{Proof of Proposition~\ref{thm:F-id} and Proposition~\ref{prop:ipw-F}}
\label{app:F-id}

The proof has three steps. We first identify the marginal recurrent-event rate by backward regression, then integrate that rate to obtain the cumulative estimand, and finally derive the equivalent inverse-probability-weighted representation.

\paragraph{Step 1 (rate-level).}
Our goal is to show that $\psi^N_{a,a^*}(u)=\EE_{L_0}\{\bar Q_0(u;L_0)\}$ for each $u\in[0,t]$.
Fix $u$, write $j=[u]$, and recall the rate contribution
\[
Z_u=I(D^{a,a^*}\ge u)\lambda^a(u\mid\calF_{u-}^{a,a^*}).
\]
By \eqref{eq:marginal-rate}, $\psi^N_{a,a^*}(u)=\EE^{a,a^*}(Z_u)$, so it suffices to prove
\[
\bar Q_0(u;L_0)=\EE^{a,a^*}(Z_u\mid L_0).
\]
Within probabilities and expectations under $P^{a,a^*}$, we suppress the regime superscripts on $D$ and the histories.
All conditional identities below are understood on intervention-reachable histories.

We first identify the transition laws used in \eqref{eq:Q-init-only}--\eqref{eq:Q0}.
Consistency and sequential mediator exchangeability identify the response kernels, while the stochastic intervention specifies the mediator kernel.
Thus, at each visit reached alive,
\begin{align*}
\PP^{a,a^*}(R_r\in\dd r'\mid H_r^R=h,D\ge t_r)
&=p_R^{r,a}(r'\mid h)\,\dd r',\\
\PP^{a,a^*}(M_r\in\dd m\mid H_r^M=h,D\ge t_r)
&=g_r^{a^*}(m\mid h)\,\dd m,\\
\PP^{a,a^*}(L_r\in\dd l\mid H_r^L=h,D\ge t_r)
&=p_L^{r,a}(l\mid h)\,\dd l.
\end{align*}
Between visits, the recurrent-event and death intensities are $\lambda^a$ and $\alpha^a$, evaluated at the intervention history.
Baseline treatment exchangeability identifies the initial arm-$a$ response law conditional on $L_0$.
Independent censoring identifies the local response kernels and event intensities from the observed risk sets, and overlap permits their evaluation at intervention-reachable histories.
Under Assumption~\ref{a:process}, these kernels and intensities determine the continuation laws appearing in the recursion.

For $j\ge1$, our next goal is to prove that each within-visit regression is the conditional mean of $Z_u$ given its corresponding history.
Equation~\eqref{eq:Q-init-only} establishes this identity for $\bar Q_{\notY}^j(u)$.
Suppose that, for some $r\le j$,
\[
\bar Q_{\notY}^r(u)=\EE^{a,a^*}(Z_u\mid H_r^{\notY},D\ge t_r).
\]
Using the three conditional laws above, the tower property gives
\begin{align*}
\EE^{a,a^*}(Z_u\mid H_r^L,D\ge t_r)
&=
\int \EE^{a,a^*}(Z_u\mid H_r^{\notY}=(H_r^L,l),D\ge t_r)\,
p_L^{r,a}(l\mid H_r^L)\,\dd l\\
&=
\int \bar Q_{\notY}^r(u;H_r^L,l)\,p_L^{r,a}(l\mid H_r^L)\,\dd l\\
&=\bar Q_L^r(u),\\[6pt]
\EE^{a,a^*}(Z_u\mid H_r^M,D\ge t_r)
&=
\int \bar Q_L^r(u;H_r^M,m)\,g_r^{a^*}(m\mid H_r^M)\,\dd m\\
&=\bar Q_M^r(u),\\[6pt]
\EE^{a,a^*}(Z_u\mid H_r^R,D\ge t_r)
&=
\int \bar Q_M^r(u;H_r^R,r')\,p_R^{r,a}(r'\mid H_r^R)\,\dd r'\\
&=\bar Q_R^r(u).
\end{align*}
The final equalities follow directly from \eqref{eq:QL}, \eqref{eq:QM}, and \eqref{eq:QR}, respectively.

We next show that \eqref{eq:QY} preserves this conditional-mean identity when moving to the preceding visit.
For $r\ge2$, $Z_u=0$ on $\{D<t_r\}$ because $u\ge t_r$.
Consequently,
\begin{align*}
&\EE^{a,a^*}(Z_u\mid H_{r-1}^{\notY},D\ge t_{r-1})\\
&\quad=
\EE^{a,a^*}\left[
I(D\ge t_r)\EE^{a,a^*}(Z_u\mid H_r^R,D\ge t_r)
\mid H_{r-1}^{\notY},D\ge t_{r-1}
\right]\\
&\quad=
\EE^{a,a^*}\left[
I(D\ge t_r)\bar Q_R^r(u)
\mid H_{r-1}^{\notY},D\ge t_{r-1}
\right]\\
&\quad=\bar Q_{\notY}^{r-1}(u),
\end{align*}
where the last equality is \eqref{eq:QY}.
This proves the induction step, including the survival factor required to reach visit $r$.

Finally, we show that the recursion reaches the required conditional mean at baseline.
After applying the preceding calculations backward to visit $1$, the same tower-property argument gives
\begin{align*}
\EE^{a,a^*}(Z_u\mid L_0)
&=
\EE^{a,a^*}\left[
I(D\ge t_1)\EE^{a,a^*}(Z_u\mid H_1^R,D\ge t_1)
\mid L_0
\right]\\
&=
\EE^{a,a^*}\left[
I(D\ge t_1)\bar Q_R^1(u)
\mid L_0
\right]\\
&=\bar Q_0(u;L_0),
\end{align*}
by the second branch of \eqref{eq:Q0}.
When $j=0$, this identity follows directly from the first branch of \eqref{eq:Q0}.
Since the intervention leaves the marginal distribution of $L_0$ unchanged,
\[
\psi^N_{a,a^*}(u)
=
\EE^{a,a^*}(Z_u)
=
\EE_{L_0}\left[\EE^{a,a^*}(Z_u\mid L_0)\right]
=
\EE_{L_0}\{\bar Q_0(u;L_0)\},
\]
which completes the rate-level proof.

\paragraph{Step 2 (cumulative form).}
The integrand is nonnegative, so Tonelli's theorem applies. Bounded $\lambda^a$, finite $\tau$, and Assumption~\ref{a:process}(i) ensure finiteness.
Therefore,
\[
F_{a,a^*}(t)=\int_0^t\EE_{L_0}[\bar Q_0(u;L_0)]\,\dd u
=\EE_{L_0}[\tilde Q_0(t;L_0)],
\]
proving Proposition~\ref{thm:F-id}.

\paragraph{Step 3 (IPW form).}
Our goal is to prove that $\EE[\int_0^t W(u)\,\dd\Nobs(u)]=F_{a,a^*}(t)$.
Since $W(u)Y(u-)=W(u)$, the compensator identity gives
\begin{equation}\label{eq:ipw-compensator}
\EE\left[\int_0^t W(u)\,\dd\Nobs(u)\right]
=
\int_0^t \EE\{W(u)\lambda^A(u)\}\,\dd u.
\end{equation}
By Steps 1 and 2, it therefore suffices to show that $\EE\{W(u)\lambda^A(u)\}=\EE_{L_0}\{\bar Q_0(u;L_0)\}$ for almost every $u$.

We first remove the censoring and treatment weights from the rate expectation.
Fix $u$ outside the finite set of visit times, write $j=[u]$, and define the factual full-data rate contribution
\[
Z_u^{\mathrm{full}}
=
I(D\ge u)\lambda^a(u\mid\calF_{u-}^{\mathrm{full}}).
\]
This contribution is defined as zero when $D<u$.
Let $\rho_s^{\mathrm{full}}$ denote the mediator density ratio evaluated at the uncensored history when $D\ge t_s$, with value one otherwise, and set $\Pi_s^{\mathrm{full}}=\prod_{r=1}^s\rho_r^{\mathrm{full}}$ and $\Pi_0^{\mathrm{full}}=1$.
On $\{C\ge u\}$, the observed and uncensored histories agree, so $\Pi(u-)=\Pi_j^{\mathrm{full}}$.
Assumption~\ref{a:cens} gives
\[
\EE\left[
\frac{I(C\ge u)}{G^C(u\mid A,L_0)}
\,\middle|\,\calF_\tau^{\mathrm{full}}
\right]=1.
\]
Consequently, the definition of $W$ in \eqref{eq:W} yields
\begin{align}
\EE\{W(u)\lambda^A(u)\}
&=
\EE\left[
\frac{I(A=a)}{\pi_a(L_0)}
\frac{I(C\ge u)}{G^C(u\mid A,L_0)}
\Pi_j^{\mathrm{full}}Z_u^{\mathrm{full}}
\right] \notag\\
&=
\EE\left[
\frac{I(A=a)}{\pi_a(L_0)}
\Pi_j^{\mathrm{full}}Z_u^{\mathrm{full}}
\right] \notag\\
&=
\EE_{L_0}\left[
\EE\{\Pi_j^{\mathrm{full}}Z_u^{\mathrm{full}}\mid A=a,L_0\}
\right].
\label{eq:ipw-remove-weights}
\end{align}
The second equality removes censoring by conditioning on the full data, and the third follows by conditioning on $(A,L_0)$.

Our remaining goal is to show that the inner expectation in \eqref{eq:ipw-remove-weights} equals $\bar Q_0(u;L_0)$.
Write $\EE_a(\cdot\mid\cdot)=\EE(\cdot\mid A=a,\cdot)$ and suppress the superscript ``full'' on histories within $\EE_a$.
The conditional identities below are used on the corresponding intervention supports, where Assumption~\ref{a:pos} applies.
Suppose first that $j\ge1$.
There are no visits between $t_j$ and $u$, so the common arm-$a$ event transition established in Step 1 and \eqref{eq:Q-init-only} give
\[
\EE_a(Z_u^{\mathrm{full}}\mid H_j^{\notY},D\ge t_j)=\bar Q_{\notY}^j(u).
\]
Since $Z_u^{\mathrm{full}}=0$ when $D<t_j$, conditioning on the post-visit history yields
\begin{equation}\label{eq:ipw-start-recursion}
\EE_a(\Pi_j^{\mathrm{full}}Z_u^{\mathrm{full}}\mid L_0)
=
\EE_a\left[
\Pi_j^{\mathrm{full}}I(D\ge t_j)\bar Q_{\notY}^j(u)
\mid L_0
\right].
\end{equation}

We next show that integrating over visit $s$ removes its mediator density ratio and replaces $\bar Q_{\notY}^s$ by $\bar Q_R^s$.
Using \eqref{eq:QL}--\eqref{eq:QR}, the three within-visit calculations are
\begin{align*}
\EE_a\{\bar Q_{\notY}^s(u)\mid H_s^L,D\ge t_s\}
&=
\int \bar Q_{\notY}^s(u;H_s^L,l)\,
p_L^{s,a}(l\mid H_s^L)\,\dd l\\
&=\bar Q_L^s(u),\\[6pt]
\EE_a\{\rho_s^{\mathrm{full}}\bar Q_{\notY}^s(u)\mid H_s^M,D\ge t_s\}
&=
\int
\frac{g_s^{a^*}(m\mid H_s^M)}{g_s^a(m\mid H_s^M)}
\bar Q_L^s(u;H_s^M,m)\,
g_s^a(m\mid H_s^M)\,\dd m\\
&=\bar Q_M^s(u),\\[6pt]
\EE_a\{\rho_s^{\mathrm{full}}\bar Q_{\notY}^s(u)\mid H_s^R,D\ge t_s\}
&=
\int \bar Q_M^s(u;H_s^R,r)\,
p_R^{s,a}(r\mid H_s^R)\,\dd r\\
&=\bar Q_R^s(u).
\end{align*}
Since $\Pi_{s-1}^{\mathrm{full}}$ is measurable with respect to the pre-$R_s$ history, the last identity implies
\begin{equation}\label{eq:reweight-tQ}
\EE_a\left[
\Pi_s^{\mathrm{full}}I(D\ge t_s)\bar Q_{\notY}^s(u)
\mid L_0
\right]
=
\EE_a\left[
\Pi_{s-1}^{\mathrm{full}}I(D\ge t_s)\bar Q_R^s(u)
\mid L_0
\right].
\end{equation}

We next move the resulting expectation to the preceding visit.
For $s\ge2$, the arm-$a$ intervisit transition agrees with the intervention transition used in \eqref{eq:QY}, so
\[
\EE_a\left[
I(D\ge t_s)\bar Q_R^s(u)
\mid H_{s-1}^{\notY},D\ge t_{s-1}
\right]
=
\bar Q_{\notY}^{s-1}(u).
\]
Because $I(D\ge t_s)=0$ when $D<t_{s-1}$, the tower property gives
\begin{align*}
&\EE_a\left[
\Pi_{s-1}^{\mathrm{full}}I(D\ge t_s)\bar Q_R^s(u)
\mid L_0
\right]\\
&\qquad=
\EE_a\left[
\Pi_{s-1}^{\mathrm{full}}I(D\ge t_{s-1})
\bar Q_{\notY}^{s-1}(u)
\mid L_0
\right].
\end{align*}
Together with \eqref{eq:reweight-tQ}, this reduces the weighted expectation at visit $s$ to the same expression at visit $s-1$.

We now complete the reduction to baseline.
Starting from \eqref{eq:ipw-start-recursion}, apply the preceding two calculations backward through the visits and use $\Pi_0^{\mathrm{full}}=1$.
The result is
\[
\EE_a(\Pi_j^{\mathrm{full}}Z_u^{\mathrm{full}}\mid L_0)
=
\EE_a\{I(D\ge t_1)\bar Q_R^1(u)\mid L_0\}
=
\bar Q_0(u;L_0).
\]
The last equality follows from the common initial arm-$a$ transition and the second branch of \eqref{eq:Q0}.
When $j=0$, there is no mediator intervention before $u$, so the same initial transition and the first branch of \eqref{eq:Q0} give $\EE_a(Z_u^{\mathrm{full}}\mid L_0)=\bar Q_0(u;L_0)$ directly.

Finally, we integrate the resulting rate identity over time.
Substituting into \eqref{eq:ipw-remove-weights} and then \eqref{eq:ipw-compensator} gives
\[
\EE\left[\int_0^t W(u)\,\dd\Nobs(u)\right]
=
\int_0^t\EE_{L_0}\{\bar Q_0(u;L_0)\}\,\dd u
=
F_{a,a^*}(t),
\]
where the final equality follows from Steps 1 and 2.
This proves Proposition~\ref{prop:ipw-F}.

\qed

\input{proof-eif}

\input{proof-dr}

\section{Additional details and results on simulations}\label{sec:app-simu}

\subsection{Data-generating process}
Recall the data-generating processes in Section~\ref{sec:sim-fb}. 
Linear centers $\mu_{\ell,s}$ with $(\ell,s) \in \{R,M,L\} \times \{1,2\}$ are defined by
\begin{align}
\mu_{R,1}&=0.30L_0,
&\mu_{R,2}&=0.20L_1+0.15R_1+0.10L_0+0.10B_1,\notag\\
\mu_{M,1}&=0.45R_1+0.35L_0+0.30,
&\mu_{M,2}&=0.45R_2+0.25M_1+0.20L_1+0.10B_1+0.25,\notag\\
\mu_{L,1}&=0.30M_1+0.20R_1+0.25L_0,
&\mu_{L,2}&=0.30M_2+0.20R_2+0.18L_1+0.08L_0.
\label{eq:sim-visit-centers}
\end{align}
Additionally, linear predictors $\eta_{\ell,s}$ with $(\ell,s) \in \{N,D\} \times \{1,2\}$ are defined by
\begin{align}
\eta_{D,1}&=-2.35+0.12L_1+0.08M_1+0.05R_1+0.04L_0,\notag\\
\eta_{N,1}&=-0.48+0.20M_1+0.08L_1+0.07R_1+0.04L_0,\notag\\
\eta_{D,2}&=-2.25+0.12L_2+0.08M_2+0.05R_2+0.04L_1+0.04B_1,\notag\\
\eta_{N,2}&=-0.52+0.20M_2+0.08L_2+0.07R_2+0.05M_1
             +0.10B_1+0.03L_0.
\label{eq:sim-rate-centers}
\end{align}

\subsection{Additional simulation results using CDR}
This appendix reports results using conditional density-ratio classification (CDR) to estimate the transport weights.
The simulation design, reference values, and figure layout are the same as in the main analysis.

The one-step correction reduces the bias of $Q$-regression when the event-rate models are misspecified, or the outcome regressions at the mediator stage use only baseline covariates.
For AIPW, both coverage measures remain close to the nominal $95\%$ level in scenarios~(i), (ii), and~(iv).
Under weight misspecification (iii), AIPW retains low bias.
Coverage based on Monte Carlo standard deviations remains close to $95\%$, whereas intervals based on standard errors estimated from the EIF show undercoverage.

\begin{figure}[!ht]
  \centering
  \includegraphics[width=0.75\textwidth]{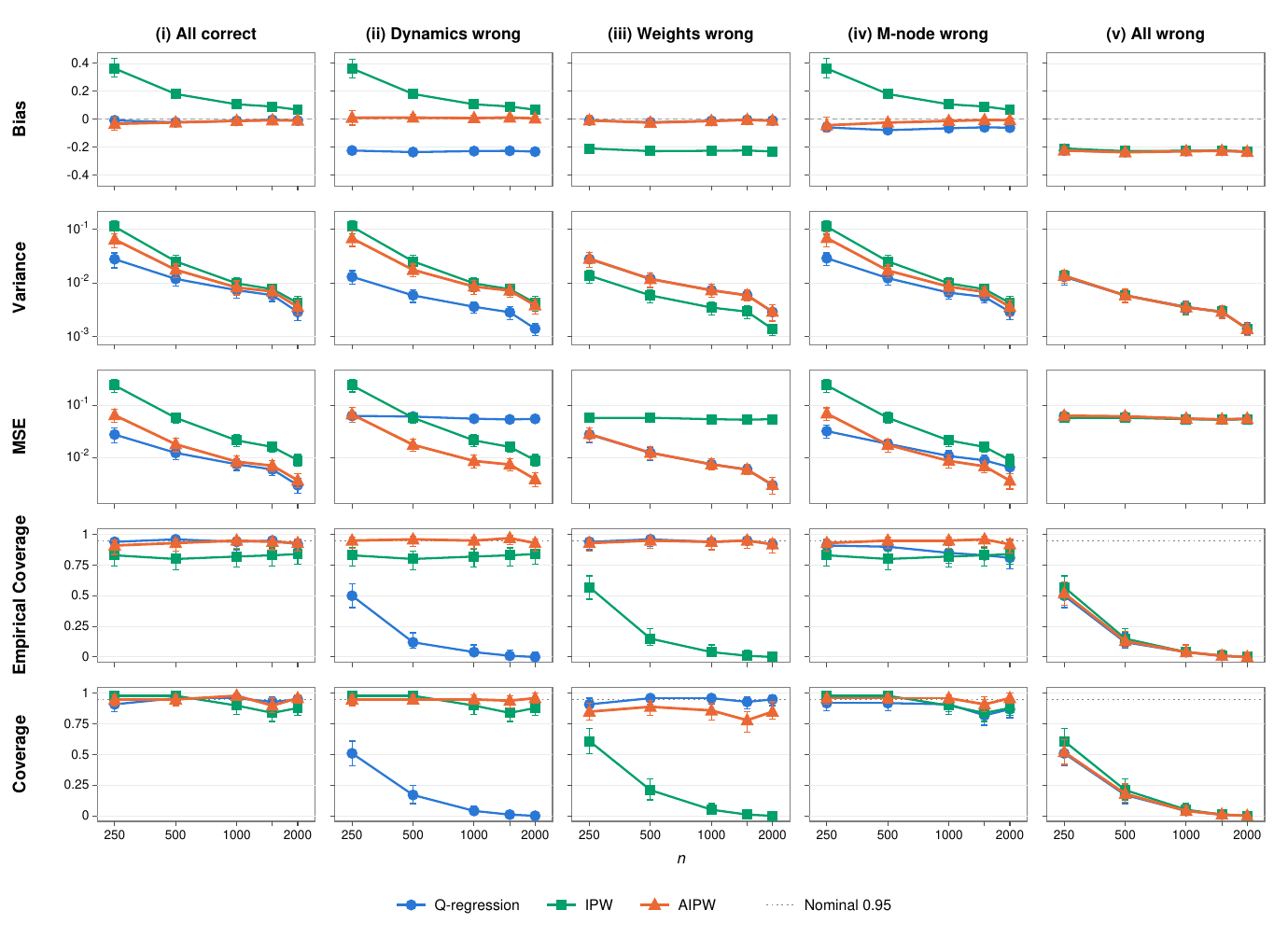}
  \caption{Benchmark DGP (truth $F_{1,0}(3)\approx1.546$, truncated-affine weights): Bias, Variance, MSE, empirical coverage, and fitted-SE coverage of $\widehat F_{1,0}(3)$ versus $n$ across the $5$ scenarios with weight functions estimated via CDR.}
  \label{fig:sim-benchmark-cdr}
\end{figure}

\begin{figure}[!ht]
  \centering
  \includegraphics[width=0.75\textwidth]{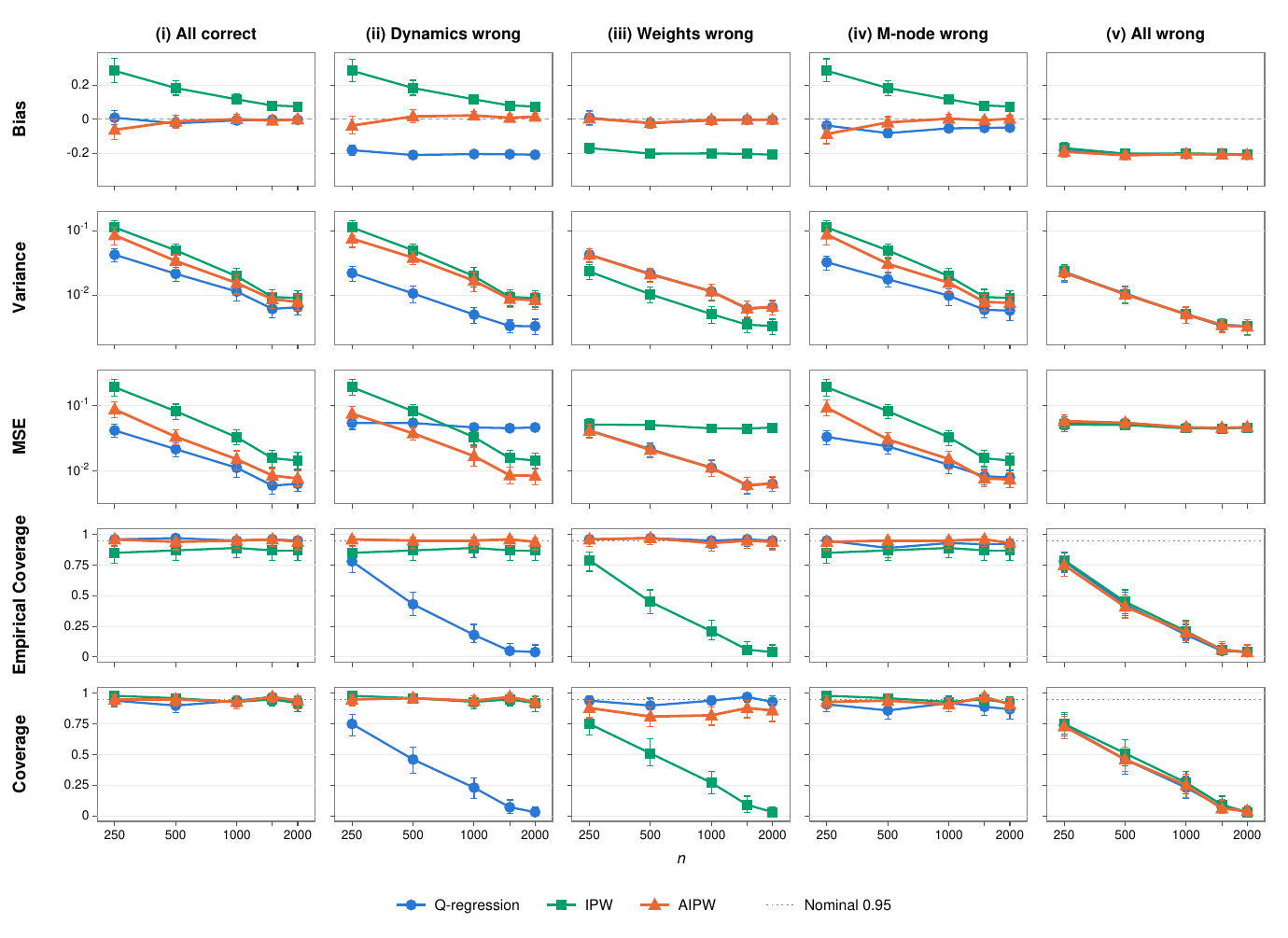}
  \caption{Frailty DGP (frailty variance$=0.6$, truth $F_{1,0}(3)\approx1.461$, truncated-affine weights): Bias, Variance, MSE, empirical coverage, and fitted-SE coverage of $\widehat F_{1,0}(3)$ versus $n$ across the five scenarios with weight functions estimated via CDR.}
  \label{fig:sim-frailty-cdr}
\end{figure}

\begin{figure}[!ht]
  \centering
  \includegraphics[width=0.75\textwidth]{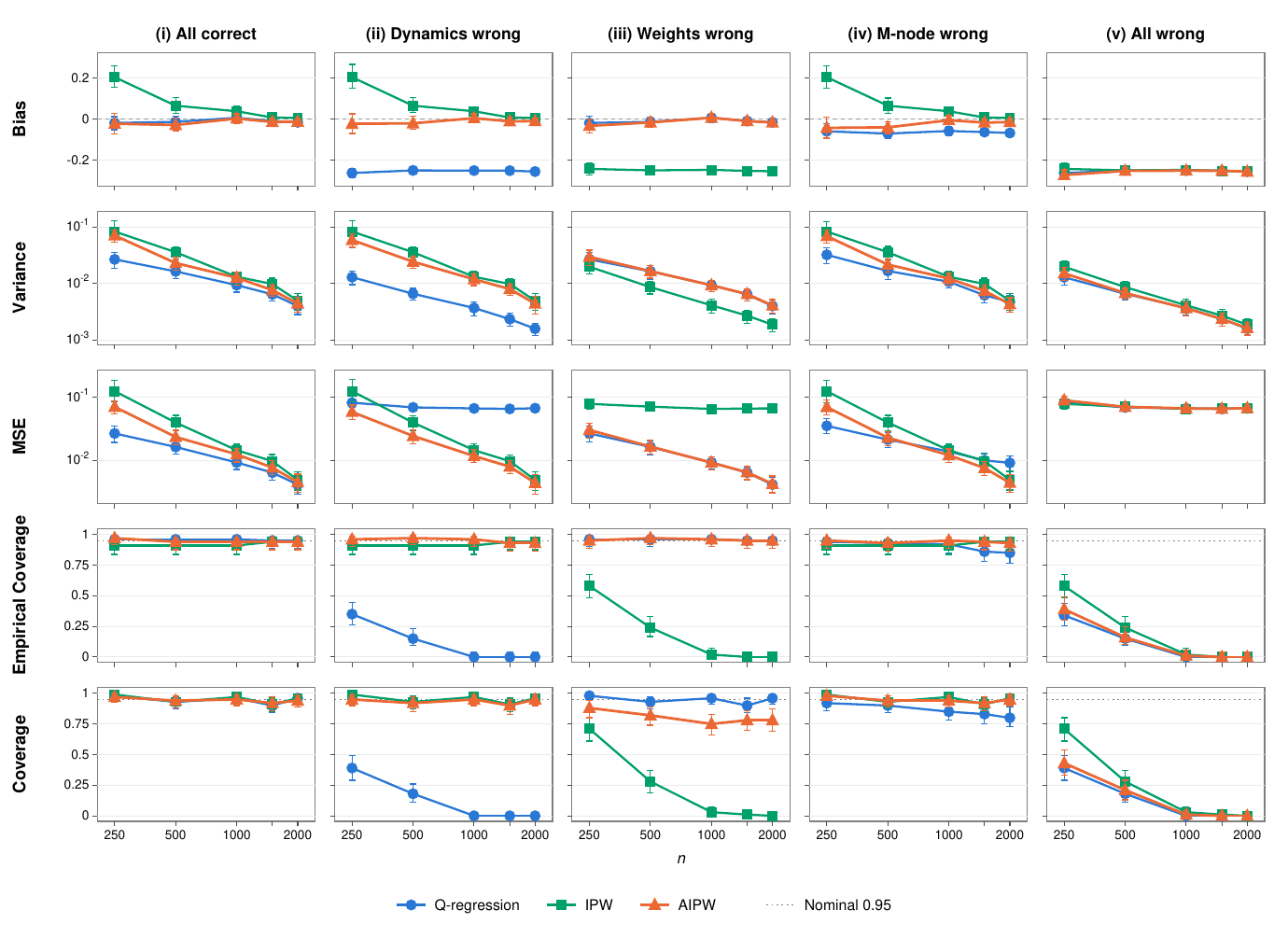}
  \caption{Benchmark DGP (truth $F_{1,0}(3)\approx1.575$, exponential-linear weights): Bias, Variance, MSE, empirical coverage, and fitted-SE coverage of $\widehat F_{1,0}(3)$ versus $n$ across the five scenarios with weight functions estimated via CDR. }
  \label{fig:sim-benchmark-expwt-cdr}
\end{figure}

\begin{figure}[!ht]
  \centering
  \includegraphics[width=0.75\textwidth]{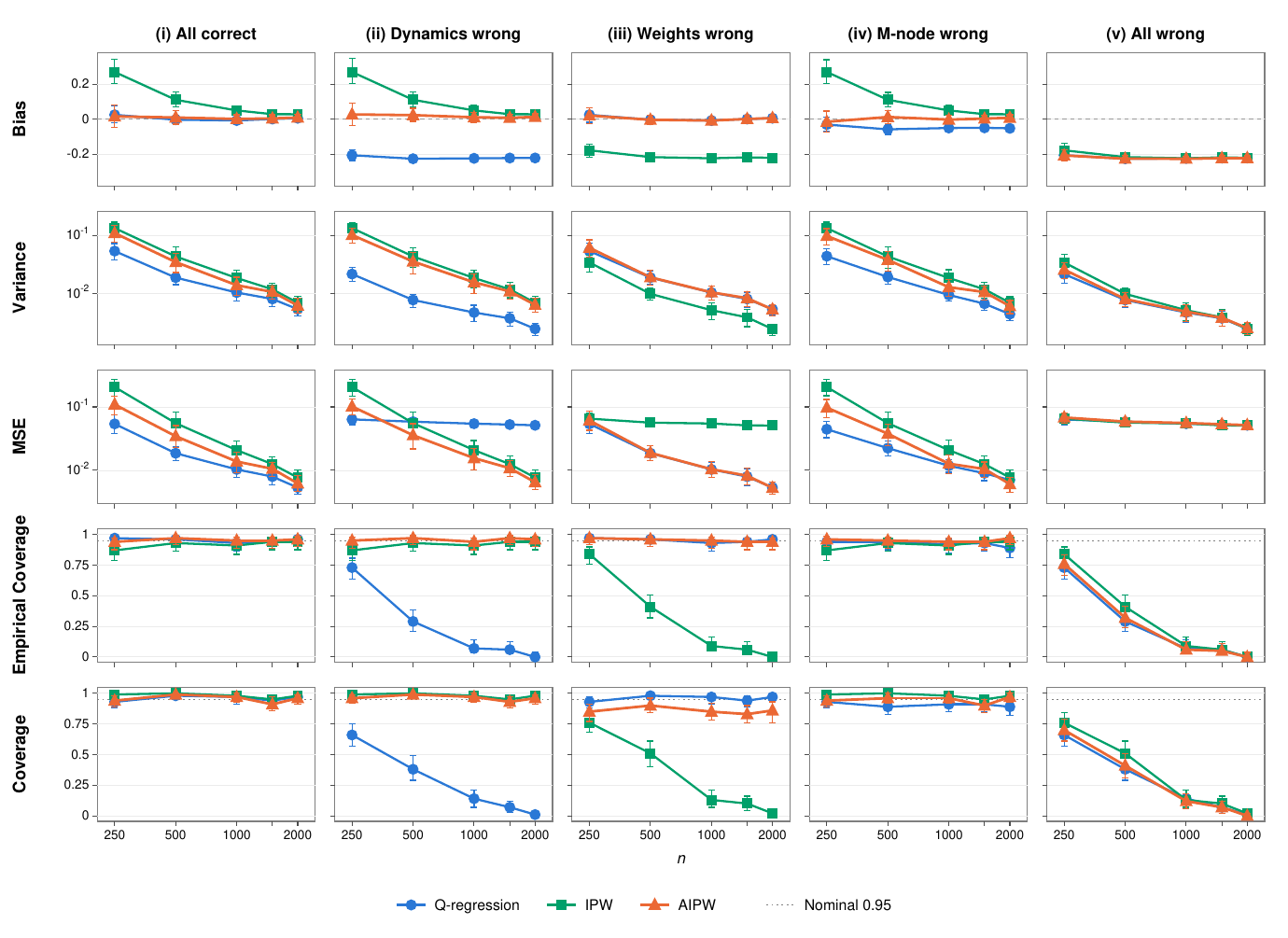}
  \caption{Frailty DGP (frailty variance$=0.6$, truth $F_{1,0}(3)\approx1.479$, exponential-linear weights): Bias, Variance, MSE, empirical coverage, and fitted-SE coverage of $\widehat F_{1,0}(3)$ versus $n$ across the five scenarios with weight functions estimated via CDR. }
  \label{fig:sim-failty-expwt-cdr}
\end{figure}

%% file: proof-eif.tex
\subsection{Proof of Theorem~\ref{thm:eif-F}}
\label{app:proof-eifF}

Our goal is to show that the function in \eqref{eq:eifF-1}--\eqref{eq:eifF-DN} is the canonical gradient of $F_{a,a^*}(t)$.
Recall the components $\varphi_{L_0}$, $\varphi_R^s$, $\varphi_M^s$, $\varphi_L^s$, $\varphi_\alpha$ and $\varphi_\lambda$ defined after Theorem~\ref{thm:eif-F}, and suppress $t$ in the visit regressions when no confusion arises.
For a regular submodel $P_\varepsilon$ with score $S$, write $\dot F(t;S)=\dot F_{a,a^*}(t;S)=\partial_\varepsilon F_{a,a^*}(P_\varepsilon;t)|_{\varepsilon=0}$.
We first pair each component with its corresponding likelihood score, and then justify the decomposition needed to combine these pairings.
Our final goal is to prove that $\varphi_F\in\calT$ and satisfies the following score identity:
\begin{equation}\label{eq:eif-defining}
\EE(\varphi_FS)=\dot F(t;S),\qquad S\in\calT.
\end{equation}

\paragraph{Baseline distribution.}
For a bounded baseline score $S=h(L_0)$ with $\EE h=0$, differentiation gives
\[
\dot F_{a,a^*}(t;S)=\EE[\tilde Q_0(t)h(L_0)]
=\EE[(\tilde Q_0(t)-F_{a,a^*}(t))h(L_0)],
\]
which indicates that $\varphi_{L_0}=\tilde Q_0(t)-F_{a,a^*}(t)$.

\paragraph{The part of the target affected by a visit.}
Our next goal is to isolate the contribution that can change when a visit-$s$ law is perturbed.
For $s\le[t]$, define $F_{a,a^*}^{\ge s}(t)=\int_{t_s}^t\psi_{a,a^*}^N(u)\,\dd u$.
Conditioning on the visit histories and applying the censoring and mediator weighting identities gives the following tail identities:
\begin{align}\label{eq:iter}
F_{a,a^*}(t)&=\EE_{L_0}\{\tilde Q_0(t)\},\notag\\
F_{a,a^*}^{\ge s}(t)
&=\EE^{a,a^*}\{I(D\ge t_s)\tilde Q_R^s(t)\}\notag\\
&=\EE(V^s\Pi_{s-1}\tilde Q_R^s)
=\EE(V^s\Pi_{s-1}\tilde Q_M^s)\notag\\
&=\EE(V^s\Pi_s\tilde Q_L^s)
=\EE(V^s\Pi_s\tilde Q_{\notY}^s).
\end{align}
The last equalities follow by integrating $R_s$, reweighting $M_s$, and integrating $L_s$, respectively.
Perturbing one visit-$s$ kernel leaves the expected burden before $t_s$ and the intervention distribution of the history immediately before that node unchanged.
The continuation function after that node also stays fixed as a function of its history argument.
Thus, for the visit derivatives below, we differentiate only the corresponding conditional integral in \eqref{eq:QL}--\eqref{eq:QR}.
All quantities on the right sides of the derivative calculations are evaluated at the unperturbed law.

\paragraph{Pre-mediator confounder at visit $s$.}
Our goal is to derive the component for $p_R^{s,a}$ from the $R$-step in the tail representation.
Perturbing $p_R^{s,a}$ gives the following score:
\[
S_R^s=I(A=a)Y(t_s-)h_R(R_s,H_s^R),\qquad
\EE(h_R\mid H_s^R,A=a,Y(t_s-)=1)=0.
\]
Differentiating the $R$-step in~\eqref{eq:iter} and centering further gives
\[
\dot F_{a,a^*}(t;S_R^s)
=\EE\!\left[V^s\Pi_{s-1}(\tilde Q_M^s-\tilde Q_R^s)h_R\right].
\]
Thus, the $R$-component takes the form
\[
\varphi_R^s=V^s\Pi_{s-1}(\tilde Q_M^s-\tilde Q_R^s).
\]

\paragraph{Mediator at visit $s$.}
We first verify two identities that express the mediator term in arm $a^*$.
Suppose the displayed products are absolutely integrable.
Here $h$ is $H_s^M$-measurable.
The first identity follows from the Radon--Nikodym definition:
\[
\EE(W_M^sh)=\int h\omega_s\,\dd\nu_s^*
=\int h\,\dd\nu_s
=\EE(V^s\Pi_{s-1}h).
\]
For an $H_s^L=(H_s^M,M_s)$-measurable $g$, let $\bar g_*(h)=\int g(h,m)g_s^{a^*}(m\mid h)\,\dd m$.
The factors in $V^{*s}\omega_s$ are measurable before the mediator on the arm-$a^*$ risk set.
Conditioning on $(A,H_s^M,Y(t_s-))$ therefore proves
\begin{align*}
\EE(W_M^sg)
&=\int\omega_s\bar g_*\,\dd\nu_s^*
=\int\bar g_*\,\dd\nu_s\\
&=\EE\left[V^s\Pi_{s-1}\int g(H_s^M,m)g_s^{a^*}(m\mid H_s^M)\,\dd m\right]
=\EE(V^s\Pi_sg).
\end{align*}
The last equality changes the mediator density from $g_s^a$ to $g_s^{a^*}$ on the arm-$a$ risk set using mediator overlap.

Now we derive the mediator component in both the off-diagonal and diagonal cases.
The relevant score has the following form, with each arm-specific score conditionally centered:
\[
S_M^s=Y(t_s-)\{I(A=a)h_a(M_s,H_s^M)+I(A=a^*)h_{a^*}(M_s,H_s^M)\}.
\]
If $a \neq a^*$, in an arm-$a$ weighted representation, the perturbation of the observed $g_s^a$ law cancels the perturbation of the denominator in $g_s^{a^*}/g_s^a$.  Only the target-kernel score remains, so~\eqref{eq:iter} and~\eqref{eq:WM-identities} give
\[
\dot F_{a,a^*}(t;S_M^s)
=\EE\!\left[V^s\Pi_s(\tilde Q_L^s-\tilde Q_M^s)h_{a^*}\right]
=\EE\!\left[W_M^s(\tilde Q_L^s-\tilde Q_M^s)h_{a^*}\right].
\]
If $a=a^*$, there is one mediator law and one score $S_M^s=I(A=a)Y(t_s-)h_a(M_s,H_s^M)$.  Here $\Pi_s=\omega_s=1$ and $W_M^s=V^s$.  Direct differentiation of the same-law recursion gives
\[
\dot F_{a,a}(t;S_M^s)=\EE\!\left[V^s(\tilde Q_L^s-\tilde Q_M^s)h_a\right].
\]
In both cases, the resulting component takes the form
\[
\varphi_M^s=W_M^s(\tilde Q_L^s-\tilde Q_M^s).
\]

\paragraph{Post-mediator confounder at visit $s$.}
Our goal is to derive the component for $p_L^{s,a}$ from the $L$-step in the tail representation.
Perturbing $p_L^{s,a}$ gives
\[
S_L^s=I(A=a)Y(t_s-)h_L(L_s,H_s^L),\qquad
\EE(h_L\mid H_s^L,A=a,Y(t_s-)=1)=0.
\]
Differentiating the $L$-step in~\eqref{eq:iter} and centering gives
\[
\dot F_{a,a^*}(t;S_L^s)
=\EE\!\left[V^s\Pi_s(\tilde Q_{\notY}^s-\tilde Q_L^s)h_L\right],
\qquad
\varphi_L^s=V^s\Pi_s(\tilde Q_{\notY}^s-\tilde Q_L^s).
\]

\paragraph{Death hazard.}
Our goal is to derive the death component from the expected future burden lost at a death.
Take a bounded predictable $\varpi$ that is zero after $t$, and hold the other conditional mechanisms fixed.
The perturbation $\alpha_\varepsilon^a=\alpha^a(1+\varepsilon\varpi)$ has the following observed-data score:
\begin{equation}\label{eq:S-alpha}
S_\alpha=I(A=a)\int_0^t\varpi(u)\,\dd M_D(u).
\end{equation}
Under the intervention law, define the integrated recurrent-event rate
\[
X_t^{a,a^*}=\int_0^t I(D^{a,a^*}\ge v)\lambda^a(v\mid\calF_{v-}^{a,a^*})\,\dd v.
\]
Let $\mathcal M_X(u)=\EE^{a,a^*}(X_t^{a,a^*}\mid\calF_u^{a,a^*})-\EE^{a,a^*}(X_t^{a,a^*})$ be its Doob martingale.  The intervention death martingale is defined by
\[
M_D^{a,a^*}(u)=I(D^{a,a^*}\le u)-\int_0^u I(D^{a,a^*}\ge v)\alpha^a(v)\,\dd v.
\]
Split $\mathcal M_X$ into the accumulated integrated rate, which is continuous at death, and its conditional remaining integral, using the continuation versions in Assumption~\ref{a:process}. At death the latter becomes zero, whereas its predictable pre-death value is~\eqref{eq:QDtilde}. 
Since there is no simultaneous recurrent event or visit, the jump of this Doob martingale is exactly $-\tilde Q_D(u;t)$. 
Compensation gives the corresponding predictable covariation
\[
\Delta\mathcal M_X(u)=-\tilde Q_D(u;t)\quad\text{at death},
\qquad
\dd\langle\mathcal M_X,M_D^{a,a^*}\rangle^p(u)
=-I(D^{a,a^*}\ge u)\tilde Q_D(u;t)\alpha^a(u)\,\dd u.
\]
Differentiating the intervention law gives $\dot F_\alpha(t;\varpi)=\EE^{a,a^*}[X_t^{a,a^*}\int_0^t\varpi(u)\,\dd M_D^{a,a^*}(u)]$.
The martingale product formula, compensation, and continuous-time transport then give the following derivative
\begin{align}\label{eq:D-pathwise-F}
\dot F_\alpha(t;\varpi)
&=-\EE^{a,a^*}\!\int_0^t I(D^{a,a^*}\ge u)\tilde Q_D(u;t)\varpi(u)\alpha^a(u)\,\dd u\notag\\
&=-\EE\!\int_0^t W(u)\tilde Q_D(u;t)\varpi(u)Y(u-)\alpha^a(u)\,\dd u.
\end{align}
The stochastic-integral isometry verifies
\[
\EE\!\left[\left\{-\int_0^tW(u)\tilde Q_D(u;t)\,\dd M_D(u)\right\}S_\alpha\right]
=\dot F_\alpha(t;\varpi).
\]
Hence, $\varphi_\alpha=-\int_0^tW(u)\tilde Q_D(u;t)\dd M_D(u)$.

\paragraph{Recurrent-event rate.}
Our goal is to derive the recurrent-event component and verify its continuation interpretation.
Take a bounded predictable $b$ that is zero after $t$, and hold the other conditional mechanisms fixed.
The perturbation $\lambda_\varepsilon^a=\lambda^a(1+\varepsilon b)$ has the score
\[
S_\lambda=I(A=a)\int_0^t b(u)\,\dd M_N(u),
\]
where $\dd M_N(u) = \dd \Nobs(u)-Y(u-)\,\lambda^A(u)\,\dd u$.
Let $Z_\varepsilon=\int_0^tW(v)\lambda_\varepsilon^a(v)\,\dd v$ and $Z_t=Z_0$.
The weight $W$ is a fixed function of the observed path, so the weighted representation gives $F_\varepsilon(t)=\EE_\varepsilon Z_\varepsilon$.
Differentiating the integrand and the law gives
\begin{equation}\label{eq:F-dot-decomp}
\dot F_\lambda(t;b)
=\EE\!\int_0^tW(u)b(u)\lambda^a(u)\,\dd u
+\EE\left[Z_t I(A=a)\int_0^t b(u)\,\dd M_N(u)\right].
\end{equation}
Define the following finite measure on $\Omega\times[0,t]$:
\[
\mu_{N,a}(\dd O,\dd u)
=I(A=a)Y(u-)\lambda^a(u)\,\dd P(O)\,\dd u.
\]
Let $\calH_{N,a}$ be the space of predictable functions modulo $\mu_{N,a}$-null sets with norm $\|b\|_{N,a}^2=\int b^2\,\dd\mu_{N,a}$. We first present the following lemma.
\begin{lemma}\label{lem:riesz-proj}
For $Z\in L^2(P)$, the following map has a unique Riesz representer $\phi_Z\in\calH_{N,a}$.
\[
b\longmapsto\EE\left[Z I(A=a)\int_0^t b(u)\,\dd M_N(u)\right]
\]
\end{lemma}
\begin{proof}
Cauchy--Schwarz and the stochastic-integral isometry bound the functional by $\|Z\|_2\|b\|_{N,a}$. The Riesz representation theorem gives existence and uniqueness in the quotient Hilbert space.
\end{proof}
Define the weighted count and the recurrent-event score:
\[
X_t^W=\int_0^tW(v)\,\dd\Nobs(v),\qquad
T_b=I(A=a)\int_0^t b(u)\,\dd M_N(u).
\]
Because $W=0$ outside arm $a$ and $WY=W$, the martingale decomposition takes the form
\begin{equation}\label{eq:X-Z-decomp}
X_t^W=Z_t+\int_0^tW(u)\,\dd M_N(u).
\end{equation}
The Riesz identity for $Z_t$ in Lemma~\ref{lem:riesz-proj} 
indicates the existence of $\phi_{Z_t}$ satisfying
\begin{equation}\label{eq:phi-QN}
\EE\left[Z_t I(A=a)\int_0^t b(u)\,\dd M_N(u)\right]
=\EE\!\int_0^tI(A=a)\phi_{Z_t}(u)b(u)Y(u-)\lambda^a(u)\,\dd u.
\end{equation}
Then, the property of $\phi_{Z_t}$ and the stochastic-integral isometry give
\[
\EE(X_t^WT_b)
=\int\{\phi_{Z_t}(u)+W(u)\}b(u)\,\dd\mu_{N,a}.
\]
Consequently, the representer in~\eqref{eq:J} has the form
\begin{equation}\label{eq:J-phi}
\calJ(u;t)=W(u)+\phi_{Z_t}(u)
\qquad\mu_{N,a}\text{-almost everywhere}.
\end{equation}

We next establish the continuation interpretation of this representer. Let $K(u)=\EE(X_t^W\mid\calF_u)$. 
For $W(u)>0$, conditional transport of the future likelihood ratios and censoring factors gives the following identity on an alive, uncensored intervisit history:
\[
K(u)=\int_{[0,u]}W(v)\,\dd\Nobs(v)
+W(u)\calV(u;t,H_u).
\]
At a recurrent-event jump, $W$ does not jump, because visits, death, and censoring do not occur simultaneously with that jump. The compatible continuation versions therefore identify the jump
\[
\Delta K(u)=W(u)\{1+\delta_N\calV(u;t)\}
\quad\text{at recurrent-event jumps}.
\]
For bounded predictable $b$ supported on $\{W>0\}$, the martingale product formula and compensation yield
\begin{align*}
\EE(X_t^WT_b)
&=\EE\!\int_0^t I(A=a)b(u)\Delta K(u)\,\dd\Nobs(u)\\
&=\int W(u)\{1+\delta_N\calV(u;t)\}b(u)\,\dd\mu_{N,a}.
\end{align*}
This argument uses conditional continuations at realized event histories and their predictable projections, rather than conditioning on a zero-probability event at a fixed time. The equality extends by continuity to square-integrable $b$ supported on $\{W>0\}$.

\begin{lemma}[Zero-weight support]\label{lem:rate-zero-support}
For $Z_t=\int_0^tW(v)\lambda^a(v)\,\dd v$, $\phi_{Z_t}=0$ and $\calJ=0$ for $\mu_{N,a}$-almost every $(O,u)$ with $W(u)=0$.
\end{lemma}
Together, the continuation calculation and the zero-support lemma establish the desired identity
\[
\calJ=W\{1+\delta_N\calV\}=W\tilde Q_N
\qquad\mu_{N,a}\text{-almost everywhere}.
\]
On $\{A\ne a\}$, $X_t^W=0$ and hence $\calJ=0$ as well, so the identity also holds under the full observed recurrence-compensator measure. The unweighted continuation reading $\tilde Q_N=1+\delta_N\calV$ assigns a value to every history where the continuation is defined, including zero-weight histories. 
Values outside these continuation domains do not affect the observed score and may be set to zero. Finally, combining~\eqref{eq:F-dot-decomp} and~\eqref{eq:phi-QN} gives
\[
\dot F_\lambda(t;b)=\int W(u)\tilde Q_N(u;t)b(u)\,\dd\mu_{N,a}.
\]
The stochastic-integral isometry gives $\varphi_\lambda=\int_0^tW(u)\tilde Q_N(u;t)\,\dd M_N(u)$.
Square integrability follows from $W,\phi_{Z_t}\in\calH_{N,a}$ and~\eqref{eq:J-phi}.

\paragraph{Orthogonal decomposition and efficiency.}\label{app:tangent-sum}
Our final goal is to prove \eqref{eq:tangent-sum} and combine the component derivatives.
For chronologically ordered scores $S_1,S_2$, conditional centering gives 
\[\EE(S_1S_2)=\EE\{S_1\EE(S_2\mid\calG_2)\}=0,\] 
where $\calG_2$ is the history before the second node.
This covers baseline, treatment, and visit scores.
The death, recurrence, and censoring score martingales are mutually orthogonal because their processes have no common jumps and continuous compensators.
For a visit score $S_X^s$ and any of these martingales $U$, no event jump occurs at $t_s$, giving the following calculation
\begin{align*}
\EE\{S_X^sU(\tau)\}
&=\EE\{S_X^sU(t_s-)\}+\EE[S_X^s\{U(\tau)-U(t_s)\}]\\
&=0+\EE[S_X^s\EE\{U(\tau)-U(t_s)\mid\calF_{t_s}\}]=0.
\end{align*}
The first term vanishes by centering before the visit node, and the second by the martingale property.
Martingale centering also gives orthogonality to baseline and treatment scores.
The finite sum of closed orthogonal spaces is closed, proving \eqref{eq:tangent-sum}.

Finally, $F_{a,a^*}(t)$ contains neither $\pi$ nor $G^C$, so those derivatives and, by orthogonality, their pairings are zero.
Index the summands by $k$, write $S=\sum_kS_k$, and set the candidate component to zero in unused summands.
The derived pairings and orthogonality establish the identity
\[
\EE\!\left[\left(\sum_k\varphi_k\right)\left(\sum_\ell S_\ell\right)\right]
=\sum_k\EE(\varphi_kS_k)
=\sum_k\dot F(t;S_k)
=\dot F(t;S).
\]
We then complete the proof of Theorem~\ref{thm:eif-F}.
\qed

\subsubsection{Proof of Lemma~\ref{lem:rate-zero-support}}
\begin{proof}
On the support of $\mu_{N,a}$, positivity makes $W(u)=0$ equivalent to $\Pi(u-)=0$. Let $\sigma=\inf\{t_s:\rho_s=0\}$, with $\inf\varnothing=\infty$. Finite nonnegative likelihood ratios make this zero absorbing: $W(v)=0$ for every $v>\sigma$. There is no recurrent-event jump at $\sigma$. For $b$ supported on $\{W=0\}$, $T_b$ is an integral over $(\sigma,t]$, whereas $Z_t=\int_0^{\sigma\wedge t}W(v)\lambda^a(v)\,\dd v$ is $\calF_{\sigma\wedge t}$-measurable. The martingale property gives $\EE(Z_tT_b)=0$. Applying~\eqref{eq:phi-QN} with $b=\phi_{Z_t}I(W=0)$, by square-integrable approximation if needed, proves $\int_{\{W=0\}}\phi_{Z_t}^2\,\dd\mu_{N,a}=0$. Equation~\eqref{eq:J-phi} gives the assertion for $\calJ$. Equivalently, $K$ becomes constant once a zero mediator ratio makes all future weighted counts vanish.
\end{proof}

%% file: proof-dr.tex
\subsection{Proof of double robustness}
\label{app:proof-dr-F}

\paragraph{Preliminaries.}

All expectations below are conditional on the relevant training fold, so the fitted nuisances are fixed functions.  
When an expression is evaluated under $P^{a,a^*}$, random variables and processes are evaluated on the corresponding stochastic-intervention history.

Before we formally prove the double-robustness result, we present the following lemmas.
\begin{lemma}\label{lem:transport}
Under Assumptions~\ref{a:consist}-\ref{a:process}, suppose the displayed products are integrable.  For every predictable full-history functional $f(u)$, every $H_s^R$-measurable $\varphi$, and every $H_s^{\notY}$-measurable $\phi$,
\begin{align}
\EE(W(u)f(u))
&=\EE^{a,a^*}\!\left[I(D\ge u)f(u)\right],\label{eq:pf-transport-cont}\\
\EE(W_R^s\varphi)
&=\EE^{a,a^*}\!\left[I(D\ge t_s)\varphi\right],\label{eq:pf-transport-R}\\
\EE(W_L^s\phi)
&=\EE^{a,a^*}\!\left[I(D\ge t_s)\phi\right].
\label{eq:pf-transport-L}
\end{align}
\end{lemma}

\begin{lemma}\label{lem:compat}
Under~\eqref{cond:compat}, $P^{a,a^*}$-almost every uncensored path satisfies
\begin{align}
\Nstar(t\wedge D)-\hat{\tilde Q}_0(t)
={}&\sum_{s=1}^{[t]}\bigl(\hat{\tilde Q}_{\notY}^s-\hat{\tilde Q}_R^s\bigr)
+\int_0^t\hat{\tilde Q}_N(u;t)\,\dd\hat M_N^{\mathrm{full}}(u)\notag\\
&-\int_0^t\hat{\tilde Q}_D(u;t)\,\dd\hat M_D^{\mathrm{full}}(u).
\label{eq:pf-pathwise}
\end{align}
\end{lemma}

\subsubsection{Proof of Theorem~\ref{thm:dr-F}}

Fix a fold $k$, condition on its training sample, write $\hat\eta=\hat\eta_{-k}$, and suppress $k$ on conditional errors and norms.  Abbreviate $F=F_{a,a^*}(t)$ and define
\[
r_R^s=\tilde Q_M^s-\tilde Q_R^s,\qquad
r_M^s=\tilde Q_L^s-\tilde Q_M^s,\qquad
r_L^s=\tilde Q_{\notY}^s-\tilde Q_L^s,
\]
with fitted analogues $\hat r_\ell^s$ for $\ell \in \{R,M,L\}$.
All cumulative values are evaluated at $t$.  
In particular,
\begin{align*}
\Delta r_R^s&=r_R^s-\hat r_R^s
=\Delta\tilde Q_M^s-\Delta\tilde Q_R^s,\\
\Delta r_M^s&=r_M^s-\hat r_M^s
=\Delta\tilde Q_L^s-\Delta\tilde Q_M^s,\\
\Delta r_L^s&=r_L^s-\hat r_L^s
=\Delta\tilde Q_{\notY}^s-\Delta\tilde Q_L^s.
\end{align*}

\paragraph{Step 1: node centering and exact expansion.}
The backward recursion gives
\begin{align*}
\EE(r_R^s\mid H_s^R,A=a,Y(t_s-)=1)&=0,\\
\EE(r_M^s\mid H_s^M,A=a^*,Y(t_s-)=1)&=0,\\
\EE(r_L^s\mid H_s^L,A=a,Y(t_s-)=1)&=0
\end{align*}
on the respective true-weight supports.  
Hence, for $\ell\in\{R,M,L\}$,
\begin{equation}
\EE(W_\ell^sr_\ell^s)=0,
\qquad
\EE(\Delta W_\ell^sr_\ell^s)=0.
\label{eq:pf-centering}
\end{equation}
This applies to the complete fitted-weight error, including errors in propensity and censoring factors.  Expanding
$\hat W_\ell^s=W_\ell^s-\Delta W_\ell^s$ and
$\hat r_\ell^s=r_\ell^s-\Delta r_\ell^s$ therefore gives
\begin{equation}
\EE(\hat W_\ell^s\hat r_\ell^s)
=-\EE(W_\ell^s\Delta r_\ell^s)
+\EE(\Delta W_\ell^s\Delta r_\ell^s).
\label{eq:pf-node}
\end{equation}
Summing the last second-order terms in~\eqref{eq:pf-node} gives exactly $\mathsf B_{\mathrm{vis}}(\hat\eta;t)$.

\paragraph{Step 2: telescope the visit block.}
Now we consider the remaining first-order terms $-\EE(W_\ell^s\Delta r_\ell^s)$ in \eqref{eq:pf-node}.
The identities~\eqref{eq:WM-identities} replace $W_M^s$ by $W_R^s$ against an $H_s^M$-measurable function and by $W_L^s$ against an $H_s^L$-measurable function.  
To telescope the linear terms, applying \eqref{eq:WM-identities} at each visit yields
\begin{align*}
\sum_\ell\EE(W_\ell^s\Delta r_\ell^s)
={}&\EE(W_R^s\Delta\tilde Q_M^s)-\EE(W_R^s\Delta\tilde Q_R^s)\\
&+\EE(W_M^s\Delta\tilde Q_L^s)-\EE(W_M^s\Delta\tilde Q_M^s)\\
&+\EE(W_L^s\Delta\tilde Q_{\notY}^s)-\EE(W_L^s\Delta\tilde Q_L^s)\\
={}&\EE(W_L^s\Delta\tilde Q_{\notY}^s)-\EE(W_R^s\Delta\tilde Q_R^s).
\end{align*}
Using $\EE[\tilde Q_0]=F$ and the identity
$\EE(W_L^s\tilde Q_{\notY}^s)=\EE(W_R^s\tilde Q_R^s)$ from~\eqref{eq:iter}, equation~\eqref{eq:pf-node} further yields
\begin{align}
\EE\{\hat{\tilde Q}_0(t)+\calA_{\mathrm{vis}}(O;t,\hat\eta)\}-F
=\mathsf B_{\mathrm{vis}}(\hat\eta;t)+\mathsf H,
\label{eq:pf-Bvis-H}
\end{align}
where we define
\begin{align}
\mathsf H=P\!\left\{\hat{\tilde Q}_0(t)
+\sum_{s=1}^{[t]}(W_L^s\hat{\tilde Q}_{\notY}^s-W_R^s\hat{\tilde Q}_R^s)\right\}-F.
\end{align}

\paragraph{Step 3: observed-data martingale terms.}
Our next goal is to calculate the expectations of the two fitted
observed-data martingale augmentation terms $\calA_D$ and $\calA_N$.
On arm $a$, subtracting the true compensators from the fitted ones gives the following identities:
\begin{align}
\dd\hat M_D(u)&=\dd M_D(u)+Y(u-)\Delta\alpha^a(u)\,\dd u,\notag\\
\dd\hat M_N(u)&=\dd M_N(u)+Y(u-)\Delta\lambda^a(u)\,\dd u.\label{eq:pf-obs-swap}
\end{align}
The fitted integrands are predictable and square-integrable, so their integrals with respect to the true observed martingales have mean zero.
Consequently, the death and recurrence augmentations have the means
\begin{align}
\EE\{\calA_D(O;t,\hat\eta)\}&=-\EE\int_0^t\hat W\hat{\tilde Q}_DY(u-)\Delta\alpha^a\,\dd u,\notag\\
\EE\{\calA_N(O;t,\hat\eta)\}&=\EE\int_0^t\hat W\hat{\tilde Q}_NY(u-)\Delta\lambda^a\,\dd u.\label{eq:pf-mart}
\end{align}
These are first-order intensity errors.

\paragraph{Step 4: evaluate the boundary cases.}
Our goal is to express $\mathsf H$ in terms of the same intensity errors with true weights.
Apply Lemma~\ref{lem:transport} to each term in $\mathsf H$.  The baseline distribution is unchanged under the stochastic intervention, and the fitted boundary values are zero after death, so
\begin{align*}
\mathsf H
=\EE^{a,a^*}\!\left[
\hat{\tilde Q}_0(t)
+\sum_{s=1}^{[t]}I(D\ge t_s)
(\hat{\tilde Q}_{\notY}^s-\hat{\tilde Q}_R^s)
-\Nstar(t\wedge D)\right].
\end{align*}Lemma~\ref{lem:compat} gives
the full-data identity
\begin{align*}
\mathsf H
={}&\EE^{a,a^*}\!\left[
\int_0^t\hat{\tilde Q}_D(u;t)\,\dd\hat M_D^{\mathrm{full}}(u)
-\int_0^t\hat{\tilde Q}_N(u;t)\,\dd\hat M_N^{\mathrm{full}}(u)
\right].
\end{align*}
Under the true intervention law, the full-data residuals decompose into their martingales and their compensator errors:
\begin{align}
\dd\hat M_D^{\mathrm{full}}(u)&=\dd M_D^{a,a^*}(u)+I(D\ge u)\Delta\alpha^a(u)\,\dd u,\notag\\
\dd\hat M_N^{\mathrm{full}}(u)&=\dd M_N^{a,a^*}(u)+I(D\ge u)\Delta\lambda^a(u)\,\dd u.\label{eq:pf-target-swap}
\end{align}
Here $M_D^{a,a^*}$ and $M_N^{a,a^*}$ subtract the true rates from the uncensored death and recurrence counts under $P^{a,a^*}$.
Their fitted predictable integrals have mean zero by Condition~\ref{cond:dr-reg}.
Applying the continuous-time transport identity to the remaining terms evaluates $\mathsf H$ under the observed law, which gives
\begin{equation}\label{eq:pf-dynkin}
\mathsf H=\EE\int_0^tW\hat{\tilde Q}_DY(u-)\Delta\alpha^a\,\dd u
-\EE\int_0^tW\hat{\tilde Q}_NY(u-)\Delta\lambda^a\,\dd u.
\end{equation}
Adding \eqref{eq:pf-Bvis-H}, \eqref{eq:pf-mart}, and \eqref{eq:pf-dynkin} replaces $W-\hat W$ by $\Delta W$.
This proves \eqref{eq:dr-exact}, with a positive death product and a negative recurrence product.

\paragraph{Step 5: combine the terms.}
Our goal is to bound the derived products by the two aggregate errors.
With sums over $s\le[t]$ and $\ell\in\{R,M,L\}$, Cauchy--Schwarz bounds the visit term.
\[
|\mathsf B_{\mathrm{vis}}|
\le\left(\sum_{s,\ell}\|\Delta W_\ell^s\|_2^2\right)^{1/2}
\left(\sum_{s,\ell}\|\Delta r_\ell^s\|_2^2\right)^{1/2}.
\]
The same inequality and the fitted-kernel bound control the two event terms.
\begin{align*}
\left|\EE\int_0^t\Delta W Y(u-)(\hat{\tilde Q}_D\Delta\alpha^a-\hat{\tilde Q}_N\Delta\lambda^a)\,\dd u\right|
&\le C_Q\|\Delta W\|_{\mathsf R,t}\{\|\Delta\alpha^a\|_{\mathsf R,t}+\|\Delta\lambda^a\|_{\mathsf R,t}\}\\
&\le\sqrt2C_Q\|\Delta W\|_{\mathsf R,t}
\{\|\Delta\alpha^a\|_{\mathsf R,t}^2+\|\Delta\lambda^a\|_{\mathsf R,t}^2\}^{1/2}.
\end{align*}
Applying Cauchy--Schwarz to the sum of these two bounds gives the asserted product bound.
\[
|\mathsf{Drift}_{n,k}(t)|\le\max(1,\sqrt2C_Q)\mathcal E_{\mathrm{wt},k}\mathcal E_{\mathrm{dyn},k}.
\]
Their stated convergence rates give the product rate directly.
\qed

\subsubsection{{Proof of Lemma~\ref{lem:coherence}}}

The compensator identity gives, for an alive target-law history at time $v$,
\[
\calV(v;t)
=\EE^{a,a^*}\!\left[
\int_v^t I(D\ge r)\lambda^a(r)\,\dd r
\,\middle|\,\calF_v^{a,a^*},D\ge v\right].
\]
For each fixed future time $r$, the backward recursion
in~\eqref{eq:Q-init-only}--\eqref{eq:Q0} is the chronological tower
expansion of $\EE^{a,a^*}\{I(D\ge r)\lambda^a(r)\mid\cdot\}$.
Fubini's theorem, followed by conditioning immediately before and immediately
after visit $t_s$, therefore gives
\[
\tilde Q_0(t)=\calV(0;t),\qquad
\tilde Q_R^s(t)=\calV(t_s-;t),\qquad
\tilde Q_{\notY}^s(t)=\calV(t_s;t).
\]
The conditional expectation in~\eqref{eq:QDtilde} is exactly the remaining
burden immediately before $u$, so $\tilde Q_D(u;t)=\calV(u-;t)$.

It remains to identify the recurrent-event kernel.  Recall $Z_t=\int_0^tW(v)\lambda^a(v)\,\dd v$ from Appendix~\ref{app:proof-eifF}, and let
\[
\mathcal M_Z(u)=\EE(Z_t\mid\calF_u)-\EE(Z_t).
\]
For clarity, let $m_Z(u;h_u)$ be a regular version of
$\EE(Z_t\mid\calF_u=h_u)-\EE(Z_t)$ and define its corresponding left-limit
version $m_Z(u-;h_{u-})$.  Thus $\mathcal M_Z$ is obtained by evaluating
$m_Z$ along the observed history.  By the predictable versions in
Assumption~\ref{a:process}(iii), its recurrent-event integrand at a
predictable history $h_{u-}$ is
\[
m_Z(u;h_{u-}\oplus_Nu)-m_Z(u-;h_{u-}).
\]
Conditional independent censoring removes the future censoring indicators, and the same sequential conditional change-of-measure argument used in Lemma~\ref{lem:transport}, applied after fixing $h_{u-}$, replaces each future mediator law chronologically by $g_s^{a^*}$.  

The predictable weight $W(u)$ is unchanged by inserting an
event at $u$.  Consequently, the conditional future part of $Z_t$ is $W(u)\calV(u;t,h_{u-}\oplus_Nu)$ after insertion and $W(u)\calV(u-;t,h_{u-})$ before insertion.  Their difference is
\[
W(u)\delta_N\calV(u;t,h_{u-}).
\]
Equivalently, on $\{A=a\}$,
\begin{equation}
\dd\langle\mathcal M_Z,M_N^A\rangle^p(u)
=W(u)\delta_N\calV(u;t)Y(u-)\lambda^a(u)\,\dd u.
\label{eq:pf-riesz-covariation}
\end{equation}
Thus, for every $b\in\calH_{N,a}$, martingale covariation gives
\begin{align*}
\EE\!\left[Z_tI(A=a)\int_0^t b(u)\,\dd M_N^A(u)\right]
=\EE\!\int_0^t W(u)\delta_N\calV(u;t)b(u)Y(u-)\lambda^a(u)\,\dd u.
\end{align*}
Comparison with~\eqref{eq:J} and uniqueness of the Riesz representer yield $W(1+\delta_N\calV) = \calJ(u;t)$ on $\{W>0\}$, which gives the weighted equality in~\eqref{eq:true-forecast-kernels}. Both sides are zero on $\{W=0\}$.
\qed

\subsubsection{{Proof of Lemma~\ref{lem:transport}}}

Our first goal is to remove censoring while retaining the full mediator history.
Define $\rho_s^{\mathrm{full}}$ by evaluating $g_s^{a^*}/g_s^a$ at $(M_s,H_s^{M,\mathrm{full}})$ when $D\ge t_s$, and set it to one after death.
Let $\Pi_s^{\mathrm{full}}=\prod_{r\le s}\rho_r^{\mathrm{full}}$ and $\Pi^{\mathrm{full}}(u-)=\prod_{t_r<u}\rho_r^{\mathrm{full}}$.
On $\{C\ge u\}$, the full and observed histories agree through $u$.
Writing $\calF_\tau^{\mathrm{full}}$ for the uncensored path together with $(A,L_0)$, Assumption~\ref{a:cens} gives
\[
\EE\!\left[\frac{I(C\ge u)}{G^C(u\mid A,L_0)}\,\middle|\,\calF_\tau^{\mathrm{full}}\right]=1.
\]
Consequently, for $u$ outside the scheduled visits, censoring and treatment weighting give
\begin{align}
\EE\{W(u)f(u)\}
&=\EE\!\left[\frac{I(A=a)}{\pi_a(L_0)}\frac{I(C\ge u)}{G^C(u\mid A,L_0)}I(D\ge u)\Pi^{\mathrm{full}}(u-)f^{\mathrm{full}}(u)\right]\notag\\
&=\EE_{L_0}\!\left[\EE\{I(D\ge u)\Pi^{\mathrm{full}}(u-)f^{\mathrm{full}}(u)\mid A=a,L_0\}\right].\label{eq:pf-censor-remove}
\end{align}
At a reached visit, independent censoring identifies the full-data mediator kernel with $g_s^a$.
Integration against its likelihood ratio changes precisely that kernel:
\[
\int\frac{g_s^{a^*}(m\mid h)}{g_s^a(m\mid h)}z(m,h)g_s^a(m\mid h)\,\dd m
=\int z(m,h)g_s^{a^*}(m\mid h)\,\dd m.
\]
Applying this equality at each visit strictly before $u$ proves \eqref{eq:pf-transport-cont}, since all response kernels remain those of arm $a$.
For \eqref{eq:pf-transport-R}, cancel censoring at $t_s$ and use $\Pi_{s-1}^{\mathrm{full}}$; for \eqref{eq:pf-transport-L}, use $\Pi_s^{\mathrm{full}}$ and then integrate $L_s$ under $p_L^{s,a}$.
These give exactly the pre-$R_s$ and post-$L_s$ intervention histories.

We also need the mediator-history identities in \eqref{eq:WM-identities}.
For an $H_s^M$-measurable $h$, the Radon--Nikodym definition gives the first identity:
\[
\EE(W_M^sh)=\int h\omega_s\,\dd\nu_s^*=\int h\,\dd\nu_s=\EE(W_R^sh).
\]
For an $H_s^L$-measurable $g$, set $\bar g_*(h)=\int g(h,m)g_s^{a^*}(m\mid h)\,\dd m$.
Conditional expectation in arm $a^*$, followed by the preceding identity and the mediator change of kernel, gives the second identity:
\[
\EE(W_M^sg)=\EE(W_M^s\bar g_*)=\EE(W_R^s\bar g_*)=\EE(W_L^sg).
\]
\qed

\subsubsection{{Proof of Lemma~\ref{lem:compat}}}

Our goal is to show directly that the left-hand side of \eqref{eq:pf-pathwise} equals its right-hand side.
Fix the training sample and an uncensored path under the true intervention law, and set $X(u)=\Nstar(u\wedge D)+\hat{\calV}(u;t)$.
Since $\Nstar(0)=0$, $\hat{\calV}(0;t)=\hat{\tilde Q}_0(t)$, and $\hat{\calV}(t;t)=0$, the left-hand side is the total change in $X$:
\[
\Nstar(t\wedge D)-\hat{\tilde Q}_0(t)=X(t)-X(0).
\]
We first express the intervisit change in $X$ using the fitted full-data residuals.
At a recurrence, $X$ jumps by $1+\delta_N\hat{\calV}=\hat{\tilde Q}_N$, and at death, it jumps by $-\hat{\calV}(u-;t)=-\hat{\tilde Q}_D$.
Between events, its derivative is the forecast derivative defined by
\begin{equation}\label{eq:working-backward}
\partial_u^0\hat{\calV}
=-\hat\lambda^a(1+\delta_N\hat{\calV})+\hat\alpha^a\hat{\calV}(u-;t).
\end{equation}
Combining these changes gives the following identity on each open intervisit interval.
\begin{align}
\dd X(u)
={}&\hat{\tilde Q}_N(u;t)\{\dd\Nstar(u\wedge D)-I(D\ge u)\hat\lambda^a(u)\,\dd u\}\notag\\
&-\hat{\tilde Q}_D(u;t)\{\dd I(D\le u)-I(D\ge u)\hat\alpha^a(u)\,\dd u\}\notag\\
={}&\hat{\tilde Q}_N(u;t)\,\dd\hat M_N^{\mathrm{full}}(u)
-\hat{\tilde Q}_D(u;t)\,\dd\hat M_D^{\mathrm{full}}(u),
\label{eq:pf-working-backward}
\end{align}
where we define
\begin{align}
\dd\hat M_D^{\mathrm{full}}(u)&=\dd I(D\le u)-I(D\ge u)\hat\alpha^a(u)\,\dd u,\notag\\
\dd\hat M_N^{\mathrm{full}}(u)&=\dd\Nstar(u\wedge D)-I(D\ge u)\hat\lambda^a(u)\,\dd u.\label{eq:pf-full-residuals}
\end{align}
Constraints in ~\eqref{cond:compat} provide the backward equation for these true histories and their event insertions, including histories in which the working rate is zero.

We next calculate the scheduled-visit jumps.
Neither recurrence nor death jumps at $t_s$, so only the forecast changes at $ t_s$.
The boundary identities in \eqref{cond:compat} give the jump, with zero contribution if the visit is not reached, i.e.,
\[
X(t_s)-X(t_s-)=I(D\ge t_s)\{\hat{\tilde Q}_{\notY}^s(t)-\hat{\tilde Q}_R^s(t)\}.
\]
Finally, local absolute continuity between events and nonexplosion allow us to add the interval changes and the finitely many jumps.
Writing $\mathcal I_t=(0,t]\setminus\{t_s:s\le[t]\}$, we obtain the required equality from left to right:
\begin{align*}
\Nstar(t\wedge D)-\hat{\tilde Q}_0(t)
&=X(t)-X(0)\\
&=\sum_{s\le[t]}\{X(t_s)-X(t_s-)\}+\int_{\mathcal I_t}\dd X(u)\\
&=\sum_{s\le[t]}I(D\ge t_s)\{\hat{\tilde Q}_{\notY}^s(t)-\hat{\tilde Q}_R^s(t)\}\\
&\quad+\int_0^t\hat{\tilde Q}_N(u;t)\,\dd\hat M_N^{\mathrm{full}}(u)
-\int_0^t\hat{\tilde Q}_D(u;t)\,\dd\hat M_D^{\mathrm{full}}(u).
\end{align*}
The residual integrals have no atom at a scheduled visit, so they extend from $\mathcal I_t$ to $[0,t]$.
The sum includes a visit at $t$ when the horizon is itself a scheduled visit.

\qed